\documentclass[journal ]{new-aiaa}
\usepackage[utf8]{inputenc}
\usepackage{textcomp}
\usepackage{bm}
\usepackage{booktabs}
\usepackage{graphicx}
\usepackage{amsmath}
\usepackage[version=4]{mhchem}
\usepackage{siunitx}
\usepackage{longtable,tabularx}
\newcommand{\F}{\mathcal{F}}
\newcommand{\p}{\bm p }
\newcommand{\R}{\mathbb R }

\newcommand{\bnu}{\bm \nu}
\newcommand{\bom}{\bm \omega}
\newcommand{\bphi}{\bm \Phi}

\newcommand{\x}{\bm x}
\newcommand{\uu}{\bm u}
\newcommand{\z}{\bm z}

\title{PINN-Based Aerodynamic Load Reconstruction and Differentiable Surrogate Modeling for Aircraft Stability Analysis}

\author{Zhen Zhang\footnote{Postdoctoral Research Associate, Division of Applied Mathematics.}, Shanqing Liu\footnote{Postdoctoral Research Associate, Division of Applied Mathematics.}, J\'er\^ome Darbon\footnote{Professor, Division of Applied Mathematics.}, and George Em Karniadakis\footnote{Professor, Division of Applied Mathematics.}}
\affil{Brown University, Providence, RI, 02912}
\author{Arjuna Flenner\footnote{Chief Engineer AI/ML, Advanced Technology Office, 3290 Patterson Ave SE, AIAA Member.} and Matt Vacanti\footnote{Senior Engineering Section Manager, Advanced Technology Office, 3290 Patterson Ave SE.}}
\affil{GE Aerospace, Grand Rapids, MI, 49512}

\begin{document}

\maketitle

\begin{abstract}
Conventional aerodynamic modeling and stability assessment often rely on point-by-point flight testing, which is costly and provides only local information near selected operating conditions. This work presents a trajectory-based framework for global aerodynamic modeling and stability analysis from maneuver data. Aerodynamic forces and moments are first approximated along individual trajectories using a physics-informed neural network constrained by the six-degree-of-freedom flight-dynamics equations. These approximated loads are used to train a global neural-network surrogate model that estimates a mapping from flight states, control inputs, and atmospheric variables to aerodynamic forces and moments. We use the differentiability of the surrogate model to compute local Jacobians and perform trim and linear stability approximation over a broad range of flight conditions. We use JSBSim to demonstrate the procedure on a simulated F-16 aircraft, and validate the linearized stability predictions against independent nonlinear free-response simulations, which confirm the recovered phugoid frequency and damping within the training envelope.
Compared with recently explored Gaussian process models for accelerated flight testing, the neural-network surrogate delivers higher accuracy and superior scalability.
The results highlight the potential of trajectory-based aerodynamic reconstruction and differentiable surrogate modeling as an efficient complement to traditional flight-test methodologies.
\end{abstract}

\section*{Nomenclature}


{\renewcommand\arraystretch{1.0}
\noindent\begin{longtable*}{@{}l @{\quad=\quad} l@{}}

\multicolumn{2}{@{}l}{\textit{Roman Symbols}}\\[2pt]

$\mathbf{A},\,A_e$ & Jacobian matrix of the linearized flat-Earth dynamics, $\partial f_r/\partial \xi$ \\
$b$ & wingspan $(\mathrm{m})$ \\
$\bar{c}$ & mean aerodynamic chord $(\mathrm{m})$ \\
$C_X,\,C_Y,\,C_Z$ & axial-, side-, and normal-force coefficients $(-)$ \\
$C_l,\,C_m,\,C_n$ & rolling-, pitching-, and yawing-moment coefficients $(-)$ \\
$F_{\mathrm{aero}}$ & aerodynamic force $(\mathrm{N})$ \\
$g$ & gravitational acceleration $(\mathrm{m/s^2})$ \\
$J$ & inertia tensor in body axes $(\mathrm{kg\,m^2})$ \\
$L,\,M,\,N$ & rolling, pitching, and yawing aerodynamic moments $(\mathrm{N\,m})$ \\
$m$ & aircraft mass $(\mathrm{kg})$ \\
$P$ & position in the navigation frame, $(x_n,\,y_n,\,z_n)$ $(\mathrm{m})$ \\
$p,\,q,\,r$ & roll, pitch, and yaw rates in body axes $(\mathrm{rad/s})$ \\
$\bar{q}$ & dynamic pressure, $\tfrac{1}{2}\rho V^2$ $(\mathrm{Pa})$ \\
$R$ & turn radius $(\mathrm{m})$ \\
$S$ & wing reference area $(\mathrm{m^2})$ \\
$T$ & thrust $(\mathrm{N})$ \\
$u,\,v,\,w$ & body-axis velocity components $(\mathrm{m/s})$ \\
$V$ & airspeed $(\mathrm{m/s})$ \\
$\bm{x}$ & full state vector, $[P^\top,\,\bm{\nu}^\top,\,\bm{\Phi}^\top,\,\bm{\omega}^\top]^\top \in \mathbb{R}^{12}$ \\
$\bm{z}$ & reduced (dynamic) state vector, $[u,v,w,p,q,r]^\top \in \mathbb{R}^{6}$ \\[4pt]

\multicolumn{2}{@{}l}{\textit{Greek Symbols}}\\[2pt]

$\alpha,\,\beta$ & angle of attack and sideslip angle $(\mathrm{rad})$ \\
$\gamma$ & flight-path angle $(\mathrm{rad})$ \\
$\delta_e,\,\delta_a,\,\delta_r$ & elevator, aileron, and rudder deflections $(\mathrm{rad})$ \\
$\zeta$ & damping ratio of an oscillatory mode $(-)$ \\
$\lambda$ & eigenvalue of the Jacobian $\mathbf{A}$ $(\mathrm{1/s})$ \\
$\bm{\nu}$ & body-axis translational velocity vector, $(u,v,w)$ $(\mathrm{m/s})$ \\
$\phi,\,\theta,\,\psi$ & roll (bank), pitch, and yaw (heading) Euler angles $(\mathrm{rad})$ \\
$\bm{\Phi}$ & Euler-angle vector, $(\phi,\theta,\psi)$ $(\mathrm{rad})$ \\
$\xi$ & dynamic state used for stability, $(\bm{\nu},\bm{\omega},\bm{\Phi})\in\mathbb{R}^{9}$ \\
$\rho$ & atmospheric density $(\mathrm{kg/m^3})$ \\
$\bm{\omega}$ & body angular-rate vector, $(p,q,r)$ $(\mathrm{rad/s})$ \\
$\omega_n$ & undamped natural frequency of a mode $(\mathrm{rad/s})$ \\[4pt]

\end{longtable*}}

\section{Introduction}
Aerodynamic modeling and stability assessment are central to aircraft analysis, control design, and flight qualification. Conventional methods typically perform performance analysis and system identification around selected operating points. In this setting, the pilot flies at a prescribed condition, where the local aerodynamic characteristics and dynamic derivatives are identified from carefully designed maneuvers, and the resulting data are used to construct local linear models \cite{Klein1989FlightData}. Classical output-error methods and subsequent flight-data identification frameworks have made this approach highly successful in practice \cite{MaineIliff1986OutputError,MorelliKlein2006Book}. Comprehensive engineering treatments of these methods may be found, for instance, in \cite{TischlerRemple2012Book}. However, this point-wise paradigm remains costly and time-consuming, and its validity is inherently local. As the dimensionality of modern flight systems increases through the interaction of translational states, rotational states, atmospheric conditions, and control inputs, constructing local models across the entire flight envelope becomes increasingly burdensome. These limitations motivate the need for more global and data-efficient approaches to aerodynamic characterization and stability analysis.

Current literature may be organized into several related themes. A first line of work develops global nonlinear aerodynamic representations directly from flight data. Early examples include multivariate orthogonal-function models and other global parametric constructions \cite{Morelli1995MOF,Morelli1998F16}. Spline-based and related smooth full-envelope models were later developed to improve flexibility and accuracy \cite{deVisser2008Splines,deVisser2010CitationII}. More recent efforts have emphasized efficient global modeling, onboard identification, and stitched full-envelope simulation architectures \cite{Morelli2012Efficient,Brandon2016,Grauer2015Global,Berger2020Learjet}. The review of de Visser \textit{et al.} further highlight the continuing importance of global aerodynamic identification in contemporary flight testing \cite{DeVisser2023Trends}.

A second line of work formulates aerodynamic characterization as a dynamics-constrained inverse problem, in which trajectory observations are used to infer latent aerodynamic coefficients, dynamic derivatives, or other hidden parameters. This viewpoint is already present in classical parameter-estimation methods for flight dynamics \cite{MaineIliff1985Theory,MaineIliff1986OutputError}. More recently, Bayesian and Gaussian-process formulations have been proposed to infer stability-relevant quantities from trajectory data. For example, Kassem \emph{et al.}~\cite{Kassem2025Bayesian} estimate dynamic stability derivatives from synthetic six-degree-of-freedom trajectories in a Bayesian setting. Harp \emph{et al.}~\cite{Harp2026PIGP} combine flight-dynamics structure with Gaussian-process priors to estimate aerodynamic quantities from arbitrary maneuvers. Johnson \emph{et al.}~\cite{Johnson2025Arbitrary} also show that continuously collected maneuver data can be used to recover meaningful aircraft characteristics, including short-period behavior.

Along the same line, physics-informed neural networks (PINNs) \cite{raissi2019physics, zhang2025conversion, zhang2025energytransformer, zhang2026operator}, have recently been used to identify hidden dynamical or aerodynamic quantities directly from observed motion. Michek \emph{et al.}~\cite{Michek2025PINN} study flight-dynamics modeling with PINNs, and further extend this direction to uncertainty quantification in \cite{Michek2024UQPINN}. Lin \emph{et al.}~\cite{Lin2025PINNAero} develop a PINN-based aerodynamic-parameter identification method for aircraft. These works demonstrate that trajectory data, together with the governing equations, can successfully recover latent information that is not directly measured. However, the inferred quantities are often partial coefficients, low-dimensional parameters, or stability derivatives, rather than complete time histories of aerodynamic forces and moments.

A third line of work seeks to learn surrogate mappings from flight states and controls to aerodynamic quantities. Global nonlinear parametric models derived from flight data constitute one important class of such surrogates \cite{Grauer2015Global}. Neural-network-based identification has also been explored for several decades, beginning with early work on aerodynamic coefficient estimation \cite{linse1993identification}. Subsequent developments used neural networks for broader nonlinear aircraft system identification and envelope-wide modeling \cite{Harris2016ANN,Bagherzadeh2018NN,Roudbari2016Envelope}. Related studies have considered impaired-aircraft dynamics and other challenging regimes \cite{Norouzi2019Impaired,Ghazi2017CitationX}. Gaussian-process surrogates provide another flexible alternative, especially when uncertainty quantification is important \cite{Schuet2021GP,Harp2026PIGP}. Reduced-order aerodynamic models and local-model-network approaches have likewise been used in control-oriented settings \cite{Ghoreyshi2014ROM,SeherWeiss2011LocalModel,Lombaerts2010FaultTolerant,Weinstein2020SPLITR}.

A fourth line of work concerns the extraction of stability information from learned or inferred models. In some studies, the emphasis is placed on recovering stability derivatives, damping characteristics, or short-period quantities from flight data \cite{Kassem2025Bayesian,Johnson2025Arbitrary}. In others, the availability of a smooth global surrogate opens the possibility of Jacobian-based local analysis over a wide operating range \cite{Grauer2015Global,Brandon2016}. Physics-based neural flight-dynamics surrogates and stitched full-envelope simulation models further illustrate how differentiable learned models may support analysis beyond a single operating point \cite{Stachiw2022FlyNet,Simmons2023eVTOL}. Existing works also validate learned models and reduced-order surrogates against held-out maneuvers, trusted simulations, or benchmark datasets \cite{deVisser2010CitationII,Morelli2013StallUpset,Ghoreyshi2014ROM}. Yet in much of the literature, the learned model and the downstream stability analysis remain only loosely coupled. In particular, relatively few works provide an end-to-end framework that estimates aerodynamic loads from trajectory data, learns a global differentiable force/moment surrogate model, and then reuses that same model for systematic local stability estimation across flight conditions.

\begin{figure}[t]
    \centering
    \includegraphics[width=0.9\linewidth]{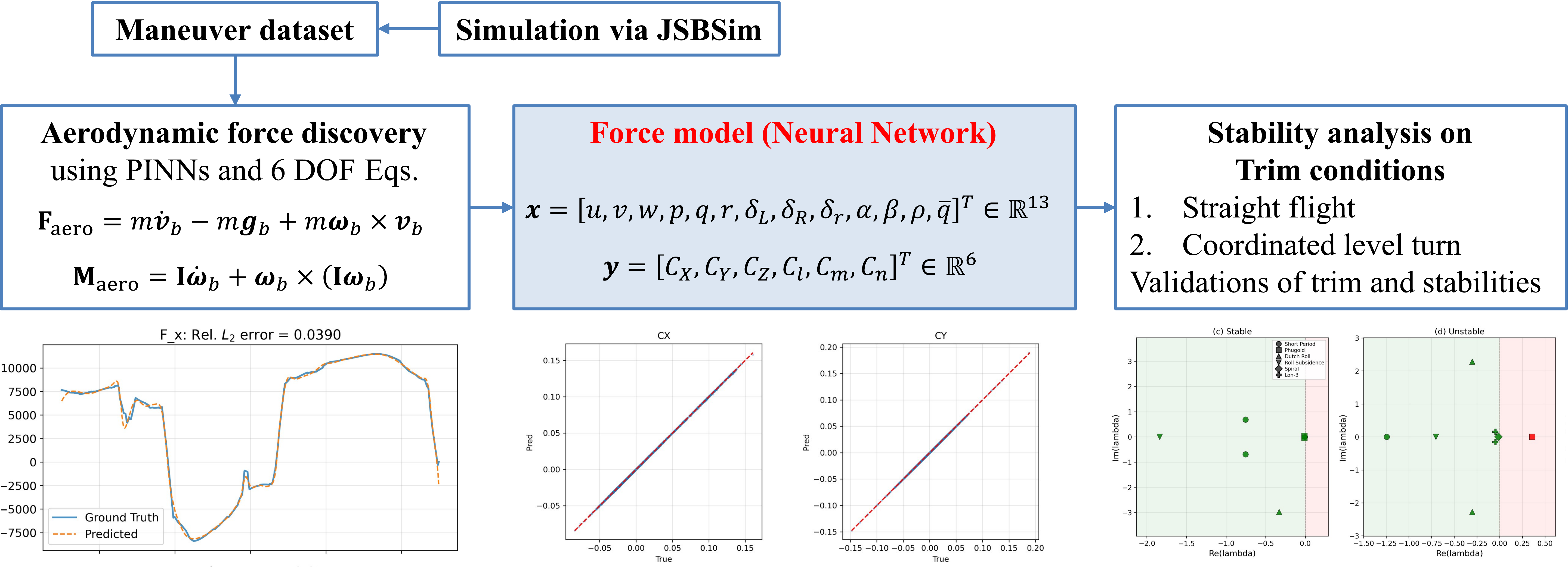}
    \caption{Overview of the proposed framework. Maneuver data from \texttt{JSBSim} are used by a PINN with the six-degree-of-freedom equations to reconstruct aerodynamic forces and moments; the recovered loads train a neural-network force model mapping the flight state, controls, and density $\mathbf{x}$ to the aerodynamic coefficients $\mathbf{y}$; and the differentiable surrogate then enables local stability analysis at trim (straight-and-level flight and coordinated turns). The bottom row shows example results from each stage.}
    \label{fig:sketch}
\end{figure}

The present work addresses this gap with Figure~\ref{fig:sketch} summarizing the workflow. We develop a trajectory-based framework that combines PINN-based aerodynamic-load reconstruction, global neural-network force/moment modeling, and differentiable stability analysis. First, using maneuver data with the six-degree-of-freedom equations of motion, a PINN-based inverse framework reconstructs aerodynamic force and moment histories along individual trajectories. These recovered loads are subsequently used to train a global neural-network surrogate that maps flight states and control inputs to aerodynamic loads. Unlike conventional point-wise procedures, the proposed approach employs the full temporal record of each maneuver, including non-equilibrium and transient segments, creating a learned model that is informed by a broader portion of the flight dynamics. Compared with Gaussian Process methods, the NN surrogate shows better accuracy and scalability. Embedded into the aircraft equations of motion and linearized on an attitude-augmented nine-state model, the learned surrogate---through automatic differentiation---yields the local Jacobians required for stability analysis. This provides a direct path to local stability analysis at trim and steady operating conditions. We demonstrate the framework on the F-16 aircraft by constructing a neural-network force and moment model and using it for trim-based local stability analysis across straight-and-level flight and coordinated turns. The results show that the learned model can identify locally stable and unstable modes over a wide range of conditions, illustrating the potential of trajectory-based aerodynamic reconstruction and differentiable surrogate modeling as an efficient and scalable complement to traditional flight-test methodologies.

\section{Nonlinear Flight-Dynamics Model}
\label{sec:model}
In this section, we introduce the nonlinear six-degree-of-freedom rigid aircraft model used throughout this work. We first specify the coordinate frames, state variables, controls, and kinematic relations, and then present the force and moment balance equations that define the dynamics. 

\subsection{Coordinate Frames, States, Controls and Kinematics}
We employ four right-handed frames: an Earth-centered inertial frame $\F_i$, an Earth-centered Earth-fixed (ECEF) frame $\F_e$, a local navigation frame $\F_n$ (north-east-down, NED), and a body-fixed frame $\F_b$ (forward-right-down, FRD); their definitions and the chain of transformations $\F_i\to\F_e\to\F_n\to\F_b$ are collected in Appendix~\ref{app:frames}. The translational velocity and the body angular rates that enter the dynamic (force and moment) balance are expressed in the body frame $\F_b$, whereas the navigation velocity and the attitude (Euler angles) are expressed relative to the NED frame $\F_n$. In particular, denote
\begin{subequations}
\begin{equation} P = (x_n, y_n, z_n)^T \in \R^3 \end{equation}
the position in the navigation frame $\F_n$, and denote \begin{equation} \nu = (u,v,w)^T \in \R^3 \end{equation} the translational velocity expressed in the body-fixed frame $\F_b$, and \begin{equation} \Phi = (\phi, \theta,\psi)^T \in \R^3 \end{equation} the Euler angles, \begin{equation}\omega = (p,q,r)^T \in \R^3 \end{equation} represents the body angular rates. 
\end{subequations}
The full state vector is therefore represented by 
\begin{equation} 
 \x = [P^T, \nu^T, \Phi^T, \omega^T]^T  
 = [x_n, y_n, z_n,u,v,w, \phi, \theta,\psi,   p,q,r  ]^T \in \R^{12} \ .
\end{equation}

The aerodynamic force and moment, however, depend only on the \emph{reduced} state
\begin{equation}\label{eq:reduced-state-z}
    z = [u,v,w,p,q,r]^\top \in \R^6 \ ,
\end{equation}
together with the control input and the atmospheric density $\rho$: they are invariant to the inertial position $P$ and to the attitude, i.e.\ to all three Euler angles $\Phi=(\phi,\theta,\psi)$, since the aerodynamic response is set by the airflow relative to the body rather than by the orientation relative to the ground (the attitude enters the dynamics only through the gravitational force $F_g$). This reduced dependence is exploited by the surrogate model developed in later sections.

Over a fixed time horizon $[0,T]$, denote $\p, \bnu, \bphi, \bom : [0,T] \to \R^3$ and $\x:[0,T]\to\R^{12}$ the corresponding processes of position, translational velocity, Euler angles, body angular rate, and full state. The kinematics are governed by the body-to-NED direction-cosine matrix $C_{n\leftarrow b}(\bphi)$ and the Euler-kinematics matrix $H(\bphi)$, both defined in Appendix~\ref{app:frames}; $H$ is well defined only when $\cos\theta\neq0$, i.e., away from the singularity $\theta=\pm\pi/2$, to which we restrict attention.

\subsection{Force and Moment Balance}

Let $m>0$ be the aircraft mass and $J\in\mathbb{R}^{3\times 3}$ the constant, symmetric positive-definite inertia tensor in body axes. Define the control vector
\begin{equation}\label{eq:control-vector}
 u_c = [ \delta_e,\ \delta_a,\ \delta_r ]^\top,
\end{equation}
collecting the elevator, aileron, and rudder deflections, with process $\uu_c:[0,T]\to\R^3$, and let $\rho$ denote the atmospheric density. In this work we do not consider wind, so the density $\rho$ is the only environmental variable retained (the dynamic pressure $\bar q=\tfrac12\rho V^2$ is a derived quantity). The body-axis force comprises an aerodynamic part $F_{\mathrm{aero}}(z,\rho)$, a thrust part $F_T(x,u_c)$, and a gravitational part $F_g(P,\Phi)$, while the body-axis moment comprises an aerodynamic part $M_{\mathrm{aero}}(z,\rho)$ and a thrust-induced part $M_T(x,u_c)$; no separate gravitational moment appears, as the body frame is centered at the center of mass. Consistent with~\eqref{eq:reduced-state-z}, the aerodynamic force and moment depend only on the reduced state $z$, the controls, and the density $\rho$.

Collecting the kinematics and the Newton--Euler dynamics, the six-degree-of-freedom rigid-aircraft model is governed by the four equations
\begin{subequations}\label{eq:gov}
\begin{align}
    \dot{\p}      &= C_{n\leftarrow b}(\bphi)\, \bnu,
        && \text{(translational kinematics)} \label{eq:transkin}\\
    \dot{\bphi}   &= H(\bphi)\, \bom,
        && \text{(rotational kinematics)} \label{eq:rotkin}\\
    m\,\dot{\bnu} &= F_{\mathrm{aero}} + F_T + F_g - m\,(\bom+2\,\bm{\omega}_e^{b})\times\bnu - m\,\bm{a}_{\mathrm{cf}}^{b},
        && \text{(translational dynamics)} \label{eq:transdyn}\\
    J\,\dot{\bom} &= M_{\mathrm{aero}} + M_T - \bom\times(J\bom) + J\,(\bom\times\bm{\omega}_e^{b}),
        && \text{(rotational dynamics)} \label{eq:rotdyn}
\end{align}
\end{subequations}
for every $t\in[0,T]$, where the frames and the maps $C_{n\leftarrow b}$ and $H$ are defined in Appendix~\ref{app:frames}. Here $\bm{\omega}_e^{b}=C_{b\leftarrow i}\,\bm{\omega}_i$ is the Earth's angular velocity resolved in the body frame ($\bm{\omega}_i=\Omega_e\,\hat{\bm z}_i$, with sidereal rate $\Omega_e$), and $\bm{a}_{\mathrm{cf}}^{b}=C_{b\leftarrow i}\big(\bm{\omega}_i\times(\bm{\omega}_i\times P_i)\big)$ is the centrifugal acceleration, with $P_i$ the inertial position and $C_{b\leftarrow i}$ the inertial-to-body transformation of Appendix~\ref{app:frames}; the Coriolis, centrifugal, and transport terms $2\bm{\omega}_e^{b}\times\bnu$, $\bm{a}_{\mathrm{cf}}^{b}$, and $J(\bom\times\bm{\omega}_e^{b})$ account for the rotation of the Earth. The system is written compactly as $\dot\x = f(\x,\uu_c,\rho)$, which serves as the dynamical foundation for the reconstruction and stability analysis developed below.

The aerodynamic force and moment appearing in~\eqref{eq:transdyn}--\eqref{eq:rotdyn} are represented through six non-dimensional coefficients. The force model maps the reduced state, controls, and density to the coefficient vector,
\begin{equation}\label{eq:coeff-map}
    (z,\,u_c,\,\rho) \;\longmapsto\; \big(C_X,\,C_Y,\,C_Z,\,C_l,\,C_m,\,C_n\big),
\end{equation}
from which the body-axis aerodynamic force and moment follow by the standard non-dimensionalization
\begin{equation}\label{eq:coeff-to-load}
    F_{\mathrm{aero}} = \bar q\, S \begin{bmatrix} C_X \\ C_Y \\ C_Z \end{bmatrix},
    \qquad
    M_{\mathrm{aero}} = \bar q\, S \begin{bmatrix} b\,C_l \\ \bar c\,C_m \\ b\,C_n \end{bmatrix},
\end{equation}
where $\bar q=\tfrac12\rho V^2$ is the dynamic pressure, $V=\lVert\bnu\rVert$ the airspeed, $S$ the wing reference area, $b$ the wingspan, and $\bar c$ the mean aerodynamic chord. The coefficient map~\eqref{eq:coeff-map} is unknown and is the object approximated by the learned force model developed in the following sections.

\section{PINN-Based Extraction of Aerodynamic Forces and Moments}

The aerodynamic force $F_{\mathrm{aero}}$ and moment $M_{\mathrm{aero}}$ are not measured in flight: onboard sensors record only state-related quantities---position, velocity, attitude, and angular rates---together with the controls $u_c$ and the density $\rho$, while the loads themselves remain latent. Even with the model~\eqref{eq:gov} in hand, the coefficient map~\eqref{eq:coeff-map}---equivalently, through~\eqref{eq:coeff-to-load}, the aerodynamic load map $(z,u_c,\rho)\mapsto(F_{\mathrm{aero}},M_{\mathrm{aero}})$---is unknown and must be inferred indirectly from trajectory data. We proceed in two stages: a trajectory-wise, physics-informed reconstruction of the hidden loads along each maneuver (Section~\ref{ssec:pinn-single}), followed by supervised training of a single global surrogate valid across maneuvers (Section~\ref{ssec:global-model}).

\subsection{Trajectory-wise inverse problem and PINN reconstruction}
\label{ssec:pinn-single}
Consider a single maneuver over $[0,T]$ with known control history $\uu_c(\cdot)$ and density history $\rho(\cdot)$, and let $t\mapsto\big(F_{\mathrm{aero}}(t),M_{\mathrm{aero}}(t)\big)$ denote the aerodynamic load histories to be recovered along it. Solving the dynamic balances~\eqref{eq:transdyn}--\eqref{eq:rotdyn} for the aerodynamic terms would express these loads algebraically in terms of the state, its time derivatives $\dot\bnu,\dot\bom$, thrust, and gravity. This direct inversion is unreliable in practice: it requires accurate $\dot\bnu$ and $\dot\bom$, whereas the available measurements are discrete, noisy, and possibly partial, so finite-difference differentiation is ill-conditioned. We therefore recover the loads as an inverse problem constrained by the governing equations~\eqref{eq:gov}, solved with a physics-informed neural network (PINN) that remains consistent with both the observed data and the rigid-body dynamics.

Two time-parameterized networks are introduced. The first approximates the full state,
\[
\mathcal{N}_x(\,\cdot\,;\theta_x):[0,T]\to\R^{12},
\qquad
t\mapsto \x_{\theta_x}(t)=\big(\p_{\theta_x},\,\bnu_{\theta_x},\,\bphi_{\theta_x},\,\bom_{\theta_x}\big)(t),
\]
and the second the latent loads along the same maneuver,
\[
\mathcal{N}_{FM}(\,\cdot\,;\theta_{FM}):[0,T]\to\R^{6},
\qquad
t\mapsto \big(F_{\theta_{FM}}(t),\,M_{\theta_{FM}}(t)\big),
\]
with reconstructed aerodynamic force $F_{\theta_{FM}}(t)\in\R^3$ and moment $M_{\theta_{FM}}(t)\in\R^3$. Time derivatives of both networks are available by automatic differentiation, so the governing equations can be enforced pointwise without numerically differentiating the data.

Given state measurements $\{x^{\mathrm{obs}}(t_i)\}_{i=1}^N$, the data loss keeps the state network close to the observations,
\begin{equation}
    \mathcal{L}_{\mathrm{data}}
    =
    \frac{1}{N}\sum_{i=1}^N
    \big\| \x_{\theta_x}(t_i)-x^{\mathrm{obs}}(t_i)\big\|^2 .
\end{equation}
The physics loss penalizes the residual of the governing equations~\eqref{eq:gov} obtained when the reconstructed state is propagated with the network loads in place of the unknown aerodynamic terms,
\begin{equation}\label{eq:pinn-residual}
    r(t) := \dot{\x}_{\theta_x}(t)
    - f\big(\x_{\theta_x}(t),\,\uu_c(t),\,\rho(t);\,F_{\theta_{FM}}(t),\,M_{\theta_{FM}}(t)\big),
\end{equation}
where $f$ is the vector field of~\eqref{eq:gov}, in the flat-Earth form of Appendix~\ref{app:frames}, with the aerodynamic force and moment supplied by $\mathcal{N}_{FM}$ instead of the true (unknown) loads; the residual thus stacks the kinematic equations~\eqref{eq:transkin}--\eqref{eq:rotkin} and the dynamic balances~\eqref{eq:transdyn}--\eqref{eq:rotdyn}, and vanishes exactly when the reconstructed state and loads satisfy the model. Over collocation points $\{\tau_j\}_{j=1}^{N_c}\subset[0,T]$,
\begin{equation}
    \mathcal{L}_{\mathrm{ODE}}
    =
    \frac{1}{N_c}\sum_{j=1}^{N_c}\big\|r(\tau_j)\big\|^2 ,
\end{equation}
and the two networks are trained jointly by minimizing
\begin{equation}
    \mathcal{L}_{\mathrm{PINN}}
    =
    \lambda_{\mathrm{data}}\,\mathcal{L}_{\mathrm{data}}
    +
    \lambda_{\mathrm{ODE}}\,\mathcal{L}_{\mathrm{ODE}},
\end{equation}
with weights $\lambda_{\mathrm{data}},\lambda_{\mathrm{ODE}}>0$. Matching the data fixes the state, while the residual~\eqref{eq:pinn-residual} forces the load network to output exactly the aerodynamic force and moment consistent with the rigid-body dynamics, yielding smooth histories $t\mapsto\big(F_{\theta_{FM}},M_{\theta_{FM}}\big)$.

\subsection{Supervised learning of a global force and moment model}
\label{ssec:global-model}
The first stage returns, for each maneuver, load histories tied to that trajectory. To obtain a single model valid across operating conditions, these reconstructions are pooled into a supervised regression. For maneuvers indexed by $k\in\{1,\dots,N_{\mathrm{traj}}\}$, the first-stage PINN provides reconstructed histories $t\mapsto\big(\x^{(k)}(t),\,F_{\mathrm{aero}}^{(k)}(t),\,M_{\mathrm{aero}}^{(k)}(t)\big)$ together with the control history $\uu_c^{(k)}$ and density history $\rho^{(k)}$. Inverting the non-dimensionalization~\eqref{eq:coeff-to-load} converts each reconstructed load into the corresponding target coefficient vector $C^{(k)}(t)=\big(C_X,C_Y,C_Z,C_l,C_m,C_n\big)^{(k)}(t)$. Sampling along each trajectory and retaining the reduced state $\z^{(k)}$ of~\eqref{eq:reduced-state-z} yields the dataset
\begin{equation}\label{eq:global-dataset}
    \mathcal{D}_{\mathrm{global}}
    =
    \Big\{\big(
    \z^{(k)}(t_i^{(k)}),\,
    \uu_c^{(k)}(t_i^{(k)}),\,
    \rho^{(k)}(t_i^{(k)}),\,
    C^{(k)}(t_i^{(k)})
    \big)\Big\}_{k,i},
\end{equation}
where $\{t_i^{(k)}\}_i$ are the sampling times along the $k$-th trajectory. We then fit a global surrogate for the coefficient map~\eqref{eq:coeff-map},
\[
    \mathcal{G}_\Theta:(z,u_c,\rho)\;\longmapsto\;\big(C_X,C_Y,C_Z,C_l,C_m,C_n\big),
\]
a neural network with trainable parameters $\Theta$, by minimizing the regression loss
\begin{equation}\label{eq:supervised-loss-global}
    \mathcal{L}_{\mathrm{sup}}(\Theta)
    =
    \frac{1}{N_{\mathrm{data}}}
    \sum_{k,i}
    \big\|
    \mathcal{G}_\Theta\big(
    \z^{(k)}(t_i^{(k)}),\,
    \uu_c^{(k)}(t_i^{(k)}),\,
    \rho^{(k)}(t_i^{(k)})
    \big)
    - C^{(k)}(t_i^{(k)})
    \big\|^2 ,
\end{equation}
where $N_{\mathrm{data}}$ is the total number of samples over all trajectories. At inference, the predicted coefficients yield the aerodynamic force and moment through~\eqref{eq:coeff-to-load}; because $\mathcal{G}_\Theta$ is differentiable, it supplies both the loads and their Jacobians for the trim and stability analysis of the next section. In this two-stage design, the first-stage PINN acts as a physics-based data-extraction tool and the second-stage surrogate as a compact, generalizable aerodynamic model.

\section{Trim Condition and Stability Analysis}
\label{sec:trim-stability}
With the global surrogate identified, trim and local stability follow from the equations of motion~\eqref{eq:gov}. The position $P$ does not enter the force and moment balances and merely drifts, so we discard it and work with the \emph{dynamic state}
\begin{equation}\label{eq:dyn-state}
    \xi = (\bnu,\bom,\bphi)\in\R^9,
\end{equation}
collecting the body velocity, body rates, and attitude. Throughout this section we neglect the Earth-rotation terms of~\eqref{eq:transdyn}--\eqref{eq:rotdyn} (Appendix~\ref{app:frames}); the flat-Earth translational and rotational dynamics are then
\begin{equation}\label{eq:flat-earth-dyn}
    m\,\dot{\bnu} = F_{\mathrm{aero}} + F_T + F_g - m\,\bom\times\bnu,
    \qquad
    J\,\dot{\bom} = M_{\mathrm{aero}} + M_T - \bom\times(J\bom),
\end{equation}
with the aerodynamic loads supplied by the surrogate through~\eqref{eq:coeff-map}--\eqref{eq:coeff-to-load} and the attitude propagated by $\dot{\bphi}=H(\bphi)\,\bom$ from~\eqref{eq:rotkin}. We write these flat-Earth dynamics compactly as $\dot\xi=f_r(\xi,u_c;\rho)$.

\subsection{Trim Conditions}
A trim condition is a steady operating point at which the dynamic balances are in equilibrium, i.e.\ the right-hand sides of~\eqref{eq:flat-earth-dyn} vanish,
\begin{equation}\label{eq:trim-def}
    F_{\mathrm{aero}} + F_T + F_g - m\,\bom\times\bnu = 0,
    \qquad
    M_{\mathrm{aero}} + M_T - \bom\times(J\bom) = 0,
\end{equation}
so that $\dot{\bnu}=\dot{\bom}=0$, complemented by algebraic constraints
\begin{equation}\label{eq:trim-constraints}
    h(\xi,u_c;\mu)=0
\end{equation}
that select the flight regime, where $\mu$ collects the prescribed quantities such as target airspeed, climb angle, and symmetry or turn-rate conditions. For instance, straight-and-level flight imposes a target speed together with $v=p=q=r=0$, whereas climb, descent, and coordinated turns correspond to other choices of $h$; the gravity term $F_g(\bphi)$ fixes the trim attitude.

Because the learned model need not satisfy~\eqref{eq:trim-def} exactly, we compute trim numerically as the constrained least-squares problem
\begin{equation}\label{eq:trim-optimization}
    \min_{\xi,\,u_c}\;\tfrac12\big\|W\,f_r(\xi,u_c;\rho)\big\|^2
    \quad\text{subject to}\quad h(\xi,u_c;\mu)=0,
\end{equation}
with weighting matrix $W$; its minimizer $(\xi_e,u_{c,e})$ is the trim point.

\subsection{Local Stability Analysis Around Trim}
Local stability is governed by the linearization of $\dot\xi=f_r(\xi,u_c;\rho)$ about the trim point. Freezing the control at its trim value ($\delta u_c\equiv0$), the perturbation $\delta\xi=\xi-\xi_e$ obeys
\begin{equation}\label{eq:frozen-linearization}
    \delta\dot\xi \approx A_e\,\delta\xi,
    \qquad
    A_e = \left.\frac{\partial f_r}{\partial \xi}\right|_{(\xi_e,u_{c,e};\rho)}.
\end{equation}
Retaining the attitude $\bphi$ as live states is essential: it lets the gravity term $F_g(\bphi)$ vary in the linearization, the velocity--attitude--gravity coupling that produces the phugoid mode. The eigenvalues of $A_e$ then characterize the local behavior: the trim point is locally exponentially stable if all have strictly negative real part and unstable if any has positive real part, while eigenvalues near the imaginary axis indicate weak damping where nonlinear effects may become relevant. Because the heading $\psi$ enters no right-hand side, one eigenvalue vanishes---a neutral heading mode---and is excluded from the stability verdict.

Since the surrogate is differentiable, $A_e$ is obtained exactly by automatic differentiation and can be evaluated at any admissible operating point, enabling systematic stability analysis across the flight envelope rather than at a few manually chosen conditions. For a quasi-trim point obtained from~\eqref{eq:trim-optimization}, the residual $r_\varepsilon:=f_r(\xi_\varepsilon,u_{c,\varepsilon};\rho)$ is generally nonzero, so the point is not an exact equilibrium; nevertheless, when $\|r_\varepsilon\|$ is small the eigenstructure of $A_\varepsilon$ remains an effective proxy for local stability.

\section{Numerical results}
\label{sec:forcenet_stability}

This section presents the numerical results for the proposed data-driven aerodynamic force and moment modeling framework and its application to stability analysis of the F-16 aircraft. Section~\ref{ssec:JSBSim} introduces the \texttt{JSBSim} simulation setup and the maneuver datasets used in this work. Section~\ref{ssec:PINN} presents the PINN-based reconstruction of aerodynamic loads from trajectory data. Section~\ref{ssec:forcenet_arch} describes the \emph{ForceNet} architecture, training setup, and prediction accuracy, and section~\ref{ssec:gp_comparison} further compares \emph{ForceNet} against two Gaussian process methods. Section~\ref{ssec:stability} presents two complementary stability analyses based on analytic Jacobians enabled by the differentiability of the learned model, and Section~\ref{ssec:validation} validates the trim and eigenvalue predictions against independent nonlinear free-response simulations.

\subsection{JSBSim Simulation and Dataset Overview}
\label{ssec:JSBSim}
To generate a sufficiently diverse dataset for aerodynamic-load reconstruction and surrogate training, we use the \texttt{JSBSim}~\cite{Berndt2004JSBSim} flight-dynamics simulator. JSBSim uses the aerodynamic buildup model to approximate the flight dynamics; The forces and moments are constructed from the stability and control derivatives as a function of the relevant variables such as the angle of attack, sideslip, Mach, and control deflections. Using the component buildup model means all of the fundamental flight dynamic modes - short period, phugoid, Dutch roll, spiral, - are well modeled. Furthermore, JSBSim include the changing flight dynamics as a function of dynamic pressure, changing gravitational forces, fuel burn and changes in the center of gravity. Note that JSBSim simulates the rigid body dynamics and does not model structural modes or aeroelastic effects; Thus, the flight dynamics for high Mach numbers and extreme maneuvers is not captured in the simulation. 

We use JSBSim to produce synthetic F-16 trajectories spanning \textbf{seven maneuver classes}---acceleration/deceleration, bank-to-bank roll, pitch doublet, roll doublet, steady-heading sideslip, wind-up turn, and yaw doublet---chosen to excite complementary parts of the aircraft dynamics, including longitudinal, lateral-directional, and turning motion. The dataset is generated from 24 human-flown reference flights distributed across the seven maneuver classes; from each reference flight, 20 additional trajectories are produced by perturbing the initial conditions while retaining the reference control-input history, so that variations in the resulting motion are induced by the initial state rather than by different pilot commands. This yields 480 trajectories in total; unlike the earlier campaigns, none were lost to stall. After trimming start-up and shut-down transients at the ends of each record, every trajectory contributes about 7{,}000 usable time samples, for approximately 3.36~million samples overall.

Altogether, these datasets provide a diverse collection of transient trajectories across different speeds, altitudes, and maneuver types, which is essential for reconstructing aerodynamic forces and moments along individual trajectories and for training a global differentiable surrogate model.
\subsection{PINN reconstruction of aerodynamic loads}
\label{ssec:PINN}
\begin{figure}[!h]
    \centering
    \includegraphics[width=0.75\linewidth]{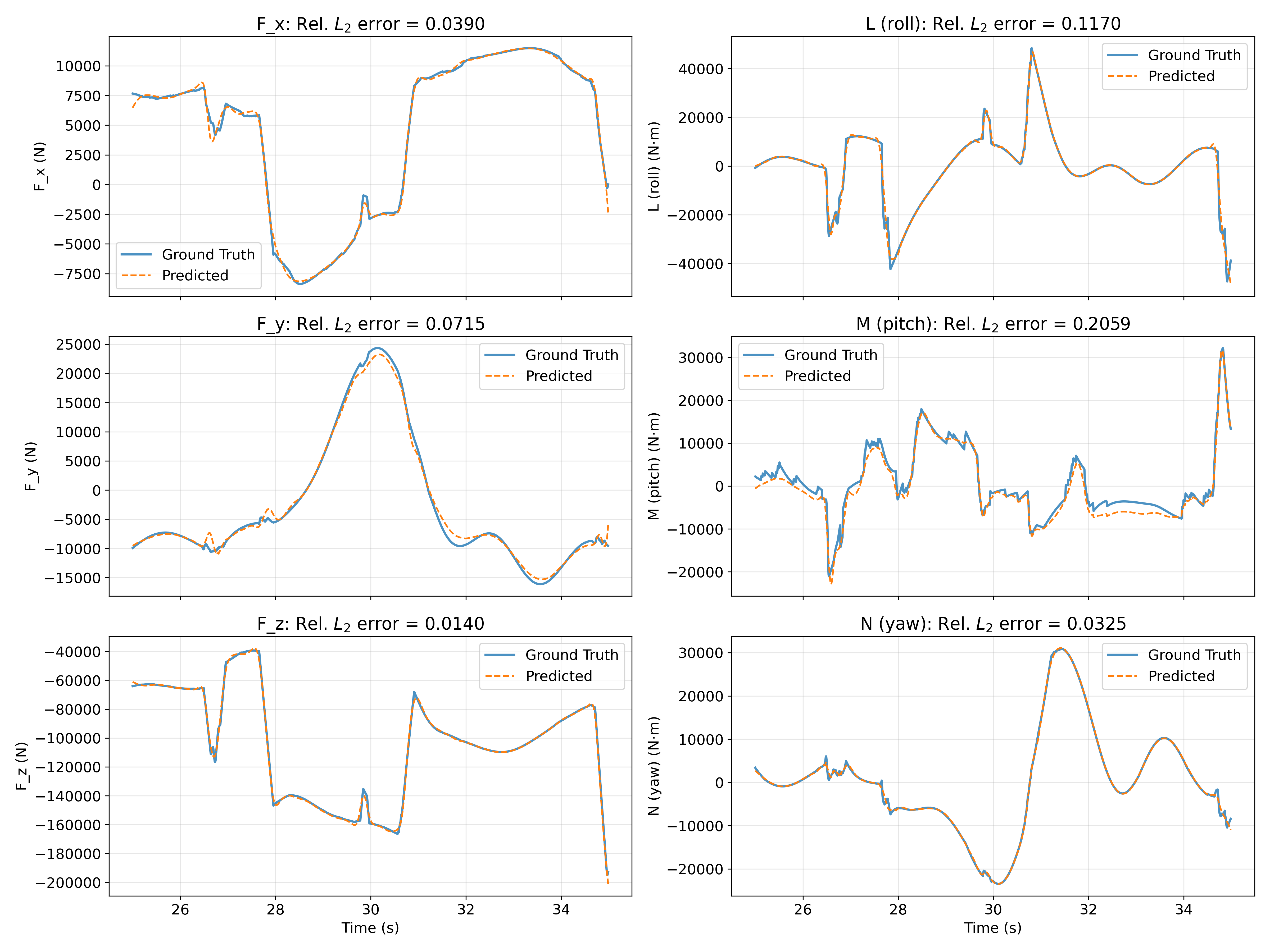}
    \caption{PINN reconstruction of aerodynamic forces and moments from observed state trajectories for one representative roll-doublet maneuver. Solid blue lines denote the reference loads, and dashed orange lines denote the PINN predictions. The reconstructed signals show good agreement with the ground truth across all six load components, with the largest discrepancies appearing in the rolling and pitching moments during rapid transients.}
    \label{fig:PINN}
\end{figure}
The reconstructed aerodynamic loads for one representative roll-doublet trajectory are shown in Fig.~\ref{fig:PINN}. Overall, the PINN recovers the major temporal trends and amplitude variations of all six load components with good fidelity. The force components are reproduced particularly well, with relative $L_2$ errors of $0.0390$, $0.0715$, and $0.0140$ for $F_x$, $F_y$, and $F_z$, respectively, indicating that the network captures both the large-scale variations and the rapid transitions along the maneuver. The yawing moment $N$ is also reconstructed accurately, with a relative $L_2$ error of $0.0325$.

The reconstruction errors are larger for the rolling and pitching moments, with relative $L_2$ errors of $0.1170$ for $L$ and $0.2059$ for $M$. Nevertheless, the predicted signals still follow the main trends of the ground-truth trajectories and capture the dominant peaks, sign changes, and transient responses. In particular, the agreement remains strong during the highly dynamic portions of the maneuver, which suggests that the PINN can effectively infer latent aerodynamic loads from state trajectories while enforcing consistency with the six-degree-of-freedom flight dynamics. These reconstructed force and moment histories then provide the target data for the second-stage supervised training of the global aerodynamic surrogate.

\subsection{ForceNet: Model Architecture and Training Data}
\label{ssec:forcenet_arch}

The global surrogate $\mathcal{G}_\Theta$ of Section~\ref{ssec:global-model}---hereafter \emph{ForceNet}---realizes the coefficient map~\eqref{eq:coeff-map} as a fully connected feedforward neural network (multi-layer perceptron) with four hidden layers of 128 neurons each, hyperbolic-tangent activations, and a linear output layer (52{,}102 trainable parameters). Its inputs are the reduced state $z$ of~\eqref{eq:reduced-state-z}, the controls $u_c$ of~\eqref{eq:control-vector}, and the density $\rho$, augmented with the derived features $\alpha$, $\beta$, and $\bar q$ and stacked into a 13-dimensional feature vector
\begin{equation}
  \mathbf{x} = \bigl[\,
    u,\; v,\; w,\;
    p,\; q,\; r,\;
    \delta_e,\; \delta_a,\; \delta_r,\;
    \alpha,\; \beta,\;
    \rho,\; \bar{q}
  \,\bigr]^\top \;\in\;\mathbb{R}^{13},
  \label{eq:nn_input}
\end{equation}
where $\alpha$ and $\beta$ are the angle of attack and sideslip (rad) and $\bar{q} = \tfrac{1}{2}\rho V^2$ is the dynamic pressure (Pa). Although $\alpha$, $\beta$, and $\bar{q}$ are derived from $(u,v,w,\rho)$, they are supplied explicitly so that the network can exploit these physically meaningful features directly. The output is the six-coefficient vector $(C_X, C_Y, C_Z, C_l, C_m, C_n)$ of~\eqref{eq:coeff-map}, from which the body-axis aerodynamic force and moment follow by the non-dimensionalization~\eqref{eq:coeff-to-load}, with wing reference area $S = 27.87\;\mathrm{m}^2$, wingspan $b = 9.14\;\mathrm{m}$, and mean aerodynamic chord $\bar{c} = 3.45\;\mathrm{m}$. Inputs and outputs are independently standardized (zero mean, unit variance) using training-set statistics.

Training data are obtained via PINN's reconstruction from the seven-maneuver v6 dataset, encompassing 480 flights and approximately 3.36 million time samples described in Section~\ref{ssec:JSBSim}. The combined dataset is split into training (70\%), validation (15\%), and test (15\%) subsets, corresponding to 2{,}351{,}999, 504{,}001, and 504{,}000 samples, respectively. The model is trained with the AdamW optimizer (initial learning rate $10^{-3}$) and mean-squared-error loss for up to 1000 epochs with early stopping (patience of 30 epochs) based on the validation loss. A \texttt{ReduceLROnPlateau} scheduler halves the learning rate
when validation loss stagnates.

Table~\ref{tab:forcenet_metrics} summarizes the test-set prediction accuracy for each aerodynamic coefficient. All six outputs achieve $R^2 > 0.9999$, with root-mean-square errors (RMSE) ranging from about $1\times 10^{-5}$ to $8\times 10^{-4}$. The yawing moment coefficient $C_n$ exhibits the lowest RMSE ($1.5\times 10^{-5}$), while the normal-force coefficient $C_Z$ has the largest ($8.2\times 10^{-4}$), reflecting the wider dynamic range of $C_Z$ across the flight envelope.

\begin{table}[h!]
  \centering
  \caption{ForceNet test-set prediction accuracy
           (504{,}000 samples).}
  \label{tab:forcenet_metrics}
  \begin{tabular}{cccc}
    \toprule
    Coefficient & RMSE & MAE & $R^2$ \\
    \midrule
    $C_X$ & $2.10 \times 10^{-4}$ & $1.25 \times 10^{-4}$ & 0.99996 \\
    $C_Y$ & $5.3 \times 10^{-5}$  & $2.7 \times 10^{-5}$  & 0.99999 \\
    $C_Z$ & $8.18 \times 10^{-4}$ & $4.12 \times 10^{-4}$ & 0.99999 \\
    $C_l$ & $1.1 \times 10^{-5}$  & $6.0 \times 10^{-6}$  & 0.99998 \\
    $C_m$ & $1.45 \times 10^{-4}$ & $7.7 \times 10^{-5}$  & 0.99997 \\
    $C_n$ & $1.5 \times 10^{-5}$  & $7.0 \times 10^{-6}$  & 0.99998 \\
    \bottomrule
  \end{tabular}
\end{table}

\begin{figure}[h!]
  \centering
  \includegraphics[width=\textwidth]{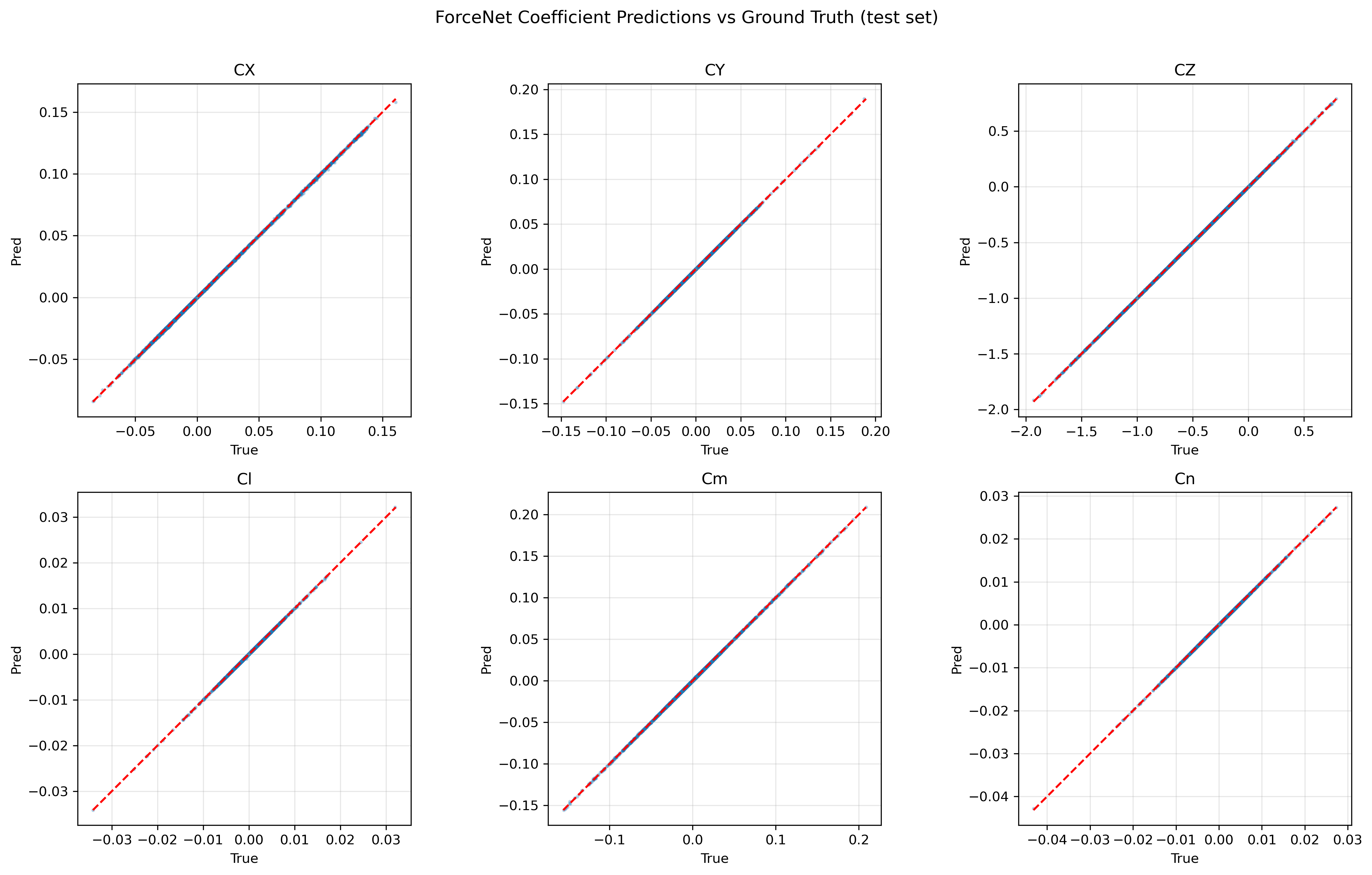}
  \caption{ForceNet coefficient predictions versus ground truth on the held-out test set. Each panel shows one of the six aerodynamic coefficients; the dashed red line indicates perfect agreement.}
  \label{fig:pred_vs_truth}
\end{figure}

Figure~\ref{fig:pred_vs_truth} shows scatter plots of predicted versus true coefficient values on the test set. Points cluster tightly along the $45^\circ$ identity line for all six outputs, confirming the high fidelity of the learned aerodynamic map.

\subsection{Comparison with Gaussian Process Models}
\label{ssec:gp_comparison}

To contextualize the performance of the neural-network surrogate, we
compare it against two Gaussian process (GP) approaches. All three
models---GP, PGP, and the neural network---use the same v6 dataset of
Section~\ref{ssec:forcenet_arch}; because exact GP inference scales
cubically, the GP models are fit to representative subsets drawn from the
same training set rather than to all of it.

A standard (exact) GP regression model is trained on a randomly sampled
subset of~$N$ points from the shared v6 training set (2{,}351{,}999
samples).  The GP places a zero-mean Gaussian process prior over the
function $C_m(\mathbf{x})$ with an \emph{automatic relevance
determination} (ARD) squared-exponential kernel:
\begin{equation}
  k(\mathbf{x},\mathbf{x}')
  = \sigma_f^2 \exp\!\left(
      -\frac{1}{2}\sum_{j=1}^{13}
        \frac{(x_j - x_j')^2}{\ell_j^2}
    \right),
  \label{eq:ard_se}
\end{equation}
where $\sigma_f^2$ is the output-scale variance and
$\{\ell_j\}_{j=1}^{13}$ are per-input length scales that encode the
relevance of each input dimension.
The hyperparameters $\boldsymbol{\theta}=(\sigma_f,\,\ell_1,\dots,\ell_{13},\,\sigma_\varepsilon)$
are optimised by maximising the log marginal likelihood using the Adam
optimiser (learning rate $0.1$, 200 iterations).  The implementation
uses GPyTorch~\cite{gardner2018gpytorch} with GPU-accelerated Cholesky
decomposition.

The key limitation of exact GP inference is its cubic computational
complexity.  Training requires factorising the $N\times N$ kernel
matrix, costing $\mathcal{O}(N^3)$ in time and $\mathcal{O}(N^2)$ in
memory, while prediction at $N_*$ test points costs
$\mathcal{O}(N^2 N_*)$.  

\begin{figure}[h!]
    \centering
    \includegraphics[width=\linewidth]{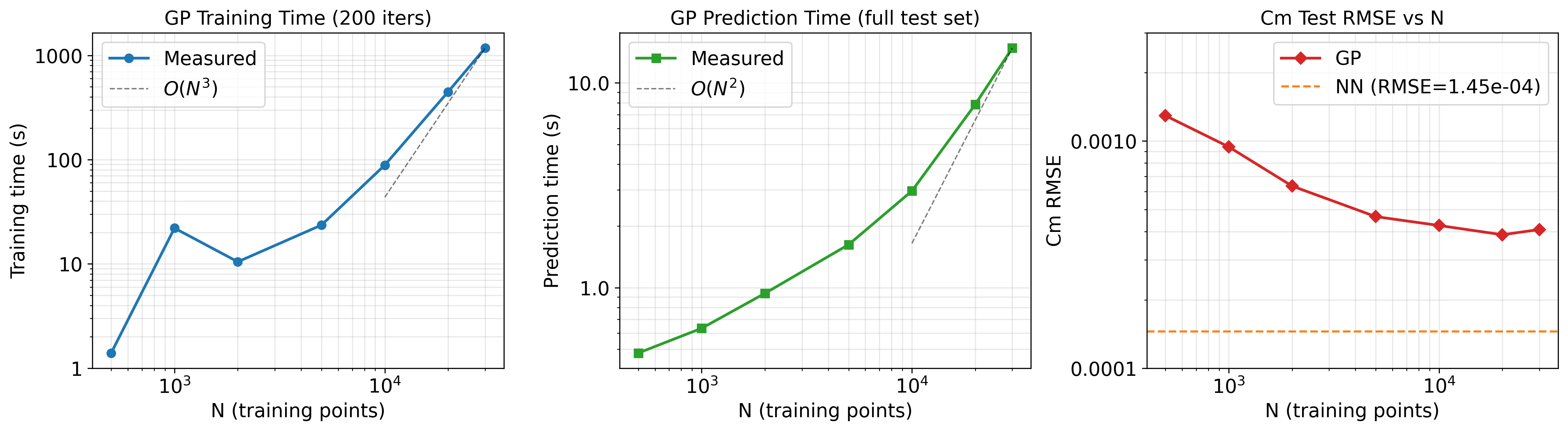}
    \caption{Computational cost and accuracy of the standard Gaussian process (GP) as the number of training points \(N\) increases. Left: measured GP training time for 200 iterations versus \(N\), showing the expected cubic scaling \(O(N^3)\). Middle: measured GP prediction time on the full test set versus \(N\), consistent with quadratic scaling \(O(N^2)\). Right: test RMSE for \(C_m\) as a function of \(N\); the GP error decreases with increasing training data, but remains above the parametric Gaussian process (PGP, \(M=2000\))and the neural network (NN) baseline.}
    \label{fig:gp}
\end{figure}

Figure~\ref{fig:gp} reports the measured training time, prediction time, and test-set RMSE for $C_m$
as the number of training points $N$ is varied from 500 to 30{,}000.
The $\mathcal{O}(N^3)$ scaling is clearly visible: training with
$N=30{,}000$ already requires approximately 20~minutes (200 iterations),
and extrapolation to the full
training set ($\sim$2.35~million points) would be computationally
prohibitive.  Furthermore, while the RMSE decreases with $N$,
it saturates around $4\times 10^{-4}$ and never reaches the NN
accuracy of $1.45\times 10^{-4}$, even at the largest $N$ tested.

To mitigate the cubic scaling, we also evaluate the \emph{parametric
Gaussian process} (PGP) of Raissi et al.~\cite{raissi2019parametric}.
The PGP compresses the full training set into $M$ hypothetical points
$\mathbf{Z}\in\mathbb{R}^{M\times d}$ with associated mean
$\mathbf{m}\in\mathbb{R}^M$ and covariance
$\mathbf{S}\in\mathbb{R}^{M\times M}$.  At each iteration, a
mini-batch of $N_e$ training samples is drawn and used to update
$(\mathbf{m},\mathbf{S})$ through Gaussian conditioning:
\begin{equation}
  \mathbf{m} \leftarrow \mathbf{m}
    + \Sigma(\mathbf{Z},\mathbf{X}_f)\,A_{GP}^{-1}
      (\mathbf{y}_e - \boldsymbol{\mu}(\mathbf{X}_f)),
  \qquad
  \mathbf{S} \leftarrow \mathbf{S}
    - \Sigma(\mathbf{Z},\mathbf{X}_f)\,A_{GP}^{-1}
      \Sigma(\mathbf{X}_f,\mathbf{Z}),
  \label{eq:pgp_update}
\end{equation}
where $A_{GP} = \Sigma(\mathbf{X}_f,\mathbf{X}_f)+\sigma_\varepsilon^2 I$
and $\Sigma$ denotes the parametric GP covariance conditioned on the
current $(\mathbf{Z},\mathbf{m},\mathbf{S})$.  The kernel
hyperparameters $\boldsymbol{\theta}$ and noise variance
$\sigma_\varepsilon^2$ are simultaneously optimised via Adam on the
negative log marginal likelihood of the hypothetical dataset.  After
training, prediction requires only $(\mathbf{Z},\mathbf{m},\mathbf{S},
\boldsymbol{\theta})$ and does not revisit the original data.
The hypothetical locations $\mathbf{Z}$ are initialised via
$k$-means clustering on the full normalised training set.  We set
$M=2{,}000$, mini-batch size $N_e=1{,}000$, and run 5{,}000
iterations with the same ARD-SE kernel~\eqref{eq:ard_se}.

\begin{table}[htbp]
  \centering
  \caption{Test-set RMSE and $R^2$ for GP ($N{=}2000$), PGP ($M{=}2000$), and NN across all six aerodynamic coefficients, all evaluated on the same v6 dataset. The GP and PGP are trained on representative subsets of the shared training set to keep exact inference tractable; the NN column is the full-data v6 model of Table~\ref{tab:forcenet_metrics}.}
  \label{tab:gp_pgp_nn_comparison}
  \begin{tabular}{l cc cc cc}
    \toprule
    & \multicolumn{2}{c}{GP ($N{=}2000$)} & \multicolumn{2}{c}{PGP ($M{=}2000$)} & \multicolumn{2}{c}{NN (full data)} \\
    \cmidrule(lr){2-3} \cmidrule(lr){4-5} \cmidrule(lr){6-7}
    Output & RMSE & $R^2$ & RMSE & $R^2$ & RMSE & $R^2$ \\
    \midrule
    $CX$ & 2.97e-03 & 0.99641 & 1.20e-03 & 0.99941 & 2.10e-04 & 0.99996 \\
    $CY$ & 8.26e-04 & 0.99958 & 4.31e-04 & 0.99988 & 5.30e-05 & 0.99999 \\
    $CZ$ & 2.02e-02 & 0.99723 & 1.08e-02 & 0.99921 & 8.18e-04 & 0.99999 \\
    $Cl$ & 1.01e-03 & 0.96775 & 7.96e-04 & 0.98009 & 1.10e-05 & 0.99998 \\
    $Cm$ & 6.74e-04 & 0.99488 & 2.98e-04 & 0.99843 & 1.45e-04 & 0.99997 \\
    $Cn$ & 2.56e-04 & 0.99522 & 1.60e-04 & 0.99813 & 1.50e-05 & 0.99998 \\
    \bottomrule
  \end{tabular}
\end{table}

Table~\ref{tab:gp_pgp_nn_comparison} shows the error of all coefficients predicted by GP, PGP, and NN surrogates. Results show that PGP is consistently better than vanilla GP, but the NN is the best model in terms of accuracy. Beyond accuracy, two structural advantages favour the neural network.
First, the GP and PGP models presented here are inherently
\emph{single-output}: a separate model must be trained for each
coefficient, with its own set of kernel hyperparameters, inducing
points, and training loop.  By contrast, the neural network naturally
maps the 13-dimensional input to all six aerodynamic coefficients
$(C_X,C_Y,C_Z,C_l,C_m,C_n)$ simultaneously through shared hidden
representations, which also facilitates the Jacobian-based stability
analysis of Section~\ref{ssec:stability}.  Second, the GP's cubic cost
makes it impractical for the full $\sim$2.35-million-sample training set, and
even the PGP, which avoids the cubic bottleneck, requires over one hour
of CPU time for a single output --- overhead
that would multiply six-fold for the complete coefficient set.

In summary, while Gaussian process models provide principled
uncertainty estimates, the neural-network surrogate is superior in both
accuracy and scalability for the multi-output aerodynamic modeling
task considered here.
\subsection{Stability Analysis}
\label{ssec:stability}
We now instantiate the trim and stability framework of Section~\ref{sec:trim-stability} on the F-16, with ForceNet supplying the aerodynamic loads. The dynamic state is $\xi=(\bnu,\bom,\bphi)$ of~\eqref{eq:dyn-state}; the flat-Earth balances~\eqref{eq:flat-earth-dyn} together with the attitude kinematics~\eqref{eq:rotkin} define $\dot\xi=f_r(\xi,u_c;\rho)$, and the aerodynamic force and moment in these balances are evaluated from ForceNet through~\eqref{eq:coeff-map}--\eqref{eq:coeff-to-load}. Thrust is modeled as a body-axis force $\mathbf{F}_{\mathrm{thrust}}=[T,0,0]^\top$ applied at an offset $\mathbf{r}_T$ from the center of gravity, contributing both a force and the moment $\mathbf{M}_{\mathrm{thrust}}=\mathbf{r}_T\times\mathbf{F}_{\mathrm{thrust}}$. As noted in Section~\ref{sec:trim-stability}, retaining the attitude $(\phi,\theta,\psi)$ as live states---rather than freezing them at the trim attitude---is what lets the gravity projection vary in the linearization, the velocity--attitude--gravity feedback that generates the phugoid mode. The advantage of the neural aerodynamic model is that the resulting Jacobian is obtained exactly by automatic differentiation.

Written out in body axes under the flat-Earth approximation, the translational dynamics~\eqref{eq:transdyn} give
\begin{equation}
  \begin{aligned}
    \dot{u} &= \frac{F_{x,\mathrm{aero}}+T}{m} - g\sin\theta
               + rv - qw, \\
    \dot{v} &= \frac{F_{y,\mathrm{aero}}}{m} + g\cos\theta\sin\phi
               - ru + pw, \\
    \dot{w} &= \frac{F_{z,\mathrm{aero}}}{m} + g\cos\theta\cos\phi
               + qu - pv,
  \end{aligned}
  \label{eq:trans_eom}
\end{equation}
and the rotational dynamics~\eqref{eq:rotdyn}, including the cross-product-of-inertia $J_{xz}$ coupling, yield
\begin{equation}
  \begin{aligned}
    \dot{p} &= \frac{J_{zz}\,L_{\mathrm{aero}}
                + J_{xz}\,N_{\mathrm{aero}}}{\Gamma}
              + \frac{J_{xz}(J_{xx}-J_{yy}+J_{zz})}{\Gamma}\,pq
              - \frac{J_{zz}(J_{zz}-J_{yy})+J_{xz}^2}{\Gamma}\,qr, \\
    \dot{q} &= \frac{M_{\mathrm{aero}}+M_{\mathrm{thrust}}
              - (J_{xx}-J_{zz})\,pr
              - J_{xz}(p^2-r^2)}{J_{yy}}, \\
    \dot{r} &= \frac{J_{xz}\,L_{\mathrm{aero}}
                + J_{xx}\,N_{\mathrm{aero}}}{\Gamma}
              + \frac{(J_{xx}-J_{yy})J_{xx}+J_{xz}^2}{\Gamma}\,pq
              + \frac{J_{xz}(J_{yy}-J_{zz}-J_{xx})}{\Gamma}\,qr,
  \end{aligned}
  \label{eq:rot_eom}
\end{equation}
where $\Gamma = J_{xx}J_{zz} - J_{xz}^2$. The attitude states evolve through the Euler kinematics~\eqref{eq:rotkin}, written out as
\begin{equation}
  \dot{\phi} = p + (q\sin\phi + r\cos\phi)\tan\theta,\quad
  \dot{\theta} = q\cos\phi - r\sin\phi,\quad
  \dot{\psi} = \frac{q\sin\phi + r\cos\phi}{\cos\theta},
  \label{eq:euler_kin}
\end{equation}
which close the velocity--attitude--gravity feedback loop.

The inertia properties are
$m = 9357.6$~kg,
$J_{xx} = 16{,}661$~kg$\cdot$m$^2$,
$J_{yy} = 77{,}427$~kg$\cdot$m$^2$,
$J_{zz} = 90{,}938$~kg$\cdot$m$^2$, and
$J_{xz} = -1437$~kg$\cdot$m$^2$.
Because the attitude angles are retained as states, the gravity components $g_x=-g\sin\theta$, $g_y=g\cos\theta\sin\phi$, $g_z=g\cos\theta\cos\phi$ are differentiated in the Jacobian rather than frozen (e.g.\ $\partial\dot u/\partial\theta=-g\cos\theta$). Thrust $T$ acts along the body $x$-axis at an offset $\mathbf{r}_T=[4.87,\,0,\,0.091]^\top$~m from the center of gravity, producing the pitching moment $M_{\mathrm{thrust}}=r_{T,z}\,T$; its value at each operating point is set by the axial-force balance of the trim solution.

Linearizing $f_r$ about each trim point as in~\eqref{eq:frozen-linearization} yields the $9\times9$ Jacobian $A_e=\partial f_r/\partial\xi$, computed here by PyTorch automatic differentiation; its eigenvalues $\lambda_i$ determine local stability, with the point stable when all $\mathrm{Re}(\lambda_i)<0$. Because $\alpha$, $\beta$, and $\bar q$ are recomputed from the state inside the differentiated dynamics, $A_e$ automatically includes their chain-rule contributions---the speed- and incidence-dependent aerodynamic derivatives---rather than treating the ForceNet inputs as independent. As noted in Section~\ref{sec:trim-stability}, the heading $\psi$ contributes an identically zero eigenvalue, which is excluded, leaving eight dynamic modes.

Eigenvalues are classified into five standard flight-dynamic modes.  Each eigenvector is decomposed into longitudinal components (indices $u, w, q, \theta$) and lateral-directional components (indices $v, p, r, \phi$).  Modes with dominant longitudinal participation are labeled \emph{Short Period} (higher natural frequency $\omega_n$) or \emph{Phugoid} (lower $\omega_n$).  Among modes with dominant lateral-directional participation, oscillatory pairs are labeled \emph{Dutch Roll}, while real eigenvalues are identified as \emph{Roll Subsidence} (larger $|\lambda|$) or \emph{Spiral} (smaller $|\lambda|$).

To ensure the reliability of stability conclusions drawn from the neural-network model, a distribution diagnostic is applied to each query point.  The $z$-score of every input and output feature is computed relative to the training-set statistics, i.e. $z_j = (x_j - \mu_j)/\sigma_j$.  Trim solutions or trajectory points where any $|z_j| > 2$ are flagged as out-of-distribution (OOD) and either rejected (for trim solving) or noted (for trajectory analysis).

\subsubsection{Straight-and-Level Flight Trim}
\label{sssec:straight_trim}

For straight flight at constant speed, the trim condition is parametrized by the dynamic pressure $\bar{q}$ and the flight-path angle $\gamma$ (positive for climb, zero for level flight, negative for descent).  At trim, the sideslip angle $\beta = 0$, the lateral velocity $v = 0$, all angular rates vanish ($p = q = r = 0$), and the aileron and rudder deflections are zero ($\delta_a = \delta_r = 0$).  The airspeed is obtained from $V = \sqrt{2\bar{q}/\rho}$, and the pitch angle is $\theta = \alpha + \gamma$.  The two unknowns $(\alpha,\,\delta_e)$ are determined by the lift and pitch balance (the roll moment vanishing by lateral symmetry):
\begin{equation}
  \begin{aligned}
    C_Z(\alpha,\delta_e)
      + \frac{mg\cos\theta}{\bar{q}\,S} &= 0
      \qquad\text{(lift--weight balance)}, \\
    C_m(\alpha,\delta_e) &= 0
      \qquad\text{(pitch moment trim)}, \\
    C_l(\alpha,\delta_e) &= 0
      \qquad\text{(roll moment, zero by symmetry)}.
  \end{aligned}
  \label{eq:trim_straight}
\end{equation}

A multi-start nonlinear least-squares solver (\texttt{scipy.optimize.least\_squares} with TRF method) is employed, sweeping over a grid of initial guesses for $\alpha$ and the control deflections.  Only solutions that satisfy the $2\sigma$ in-distribution gate are retained.

A grid of 12 dynamic pressures $\bar{q}\in[4000,\,15000]$~Pa and 4 non-negative flight-path angles $\gamma\in\{0^\circ,\,10^\circ,\,20^\circ,\,30^\circ\}$ is explored, yielding 48 candidate points. Only level flight and climb are considered so that the required thrust is non-negative; trim points that would demand negative thrust are discarded. All 48 points converge to trim solutions within the training envelope.

\begin{figure}[h!]
  \centering
  \includegraphics[width=\textwidth]{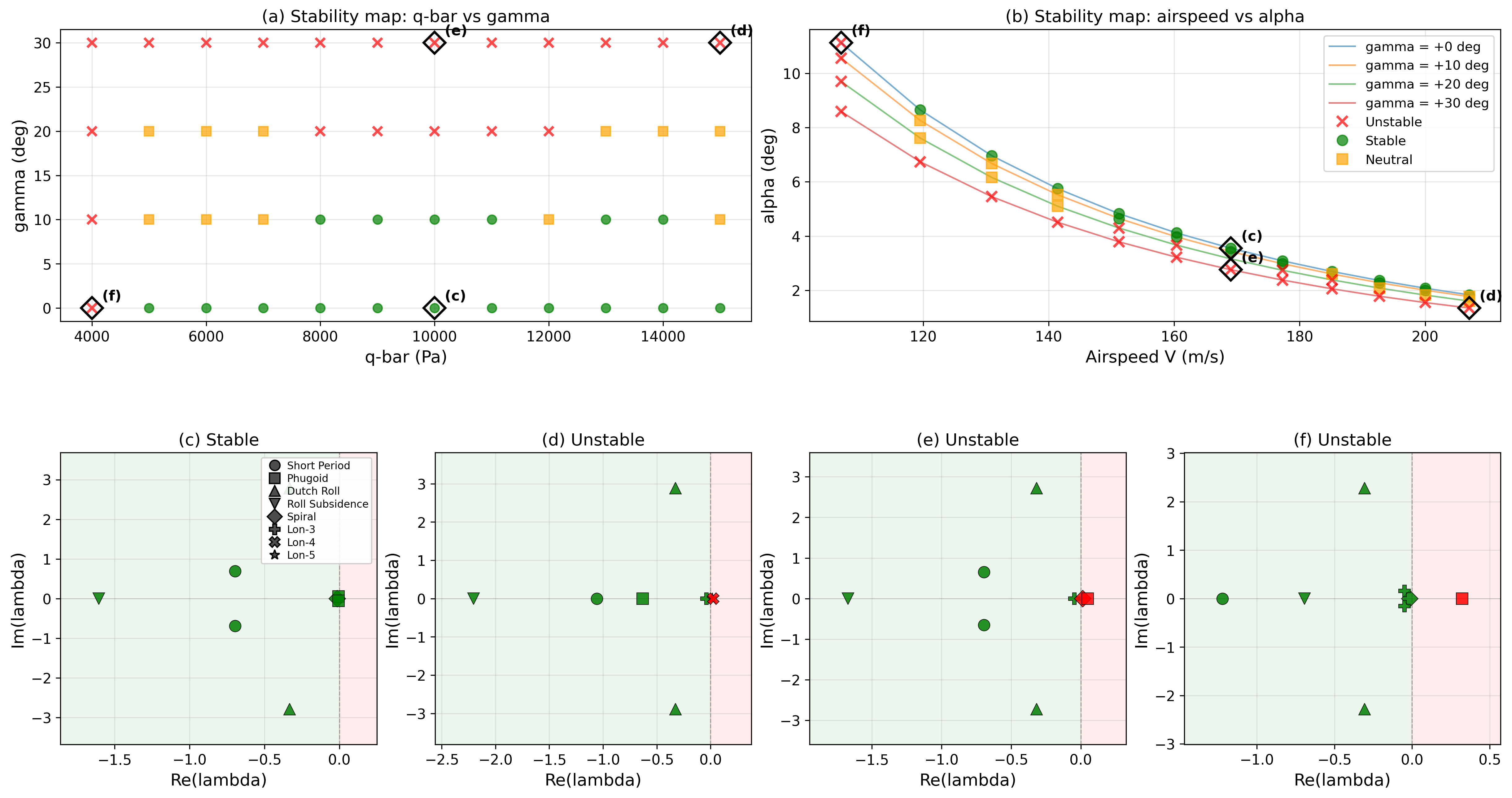}
  \caption{Straight-flight stability results from the 9-DOF (gravity-coupled) analysis. \emph{Top:} stability maps in the $(\bar q,\gamma)$ and airspeed--angle-of-attack planes, with lines connecting trim points at fixed flight-path angle $\gamma$ (green = stable, orange = neutral, red = unstable). \emph{Bottom:} representative Jacobian eigenvalue spectra; the low-dynamic-pressure case ($\bar q=4000$~Pa, $\gamma=0^\circ$) exhibits a divergent aperiodic Phugoid eigenvalue in the right half-plane, while higher-$\bar q$ cases are stable or only mildly Spiral-unstable.}
  \label{fig:stability_V_alpha}
\end{figure}

Figure~\ref{fig:stability_V_alpha} shows the stability classification in the $(V,\alpha)$ plane, with connecting lines for each flight-path angle. With gravity retained as a live coupling in the $9\times 9$ Jacobian, the eigenvalue analysis yields 17 stable, 11 neutral ($0<\max\mathrm{Re}(\lambda_i)<0.01$), and 20 unstable points. The instabilities are of two distinct kinds. First, a strongly divergent aperiodic \emph{Phugoid} appears at the lowest dynamic pressure ($\bar{q}=4000$~Pa, $V\approx107$~m/s), with $\max\mathrm{Re}(\lambda)\approx+0.32$; as $\bar{q}$ increases the Phugoid eigenvalue returns to the left half-plane. Second, a mildly unstable \emph{Spiral} mode ($\max\mathrm{Re}(\lambda)\lesssim+0.02$) occurs at many higher-$\bar{q}$ points---a slow aperiodic bank divergence that is common for this class of aircraft and that only becomes visible once the roll-attitude state $\phi$ is included in the linearization. This 9-DOF picture is markedly less benign than a gravity-frozen 6-DOF analysis, which cannot represent either mechanism.

\subsubsection{Coordinated Level Turn}
\label{sssec:coord_turn}

For a coordinated level turn (constant altitude, zero sideslip), the flight condition is specified by the atmospheric density $\rho$, the airspeed $V$, and the turn radius $R$.  The bank angle and turn rate are derived from the equilibrium of centripetal and gravitational forces:
\begin{equation}
  \phi = \arctan\!\Bigl(\frac{V^2}{gR}\Bigr),
  \qquad
  \dot{\psi} = \frac{V}{R},
  \qquad
  n = \frac{1}{\cos\phi},
  \label{eq:turn_kinematics}
\end{equation}
where $n$ is the load factor. The body-axis angular rates are related to the turn rate via the Euler kinematic equations (with $\beta=0$, $v=0$):
\begin{equation}
  p = -\dot{\psi}\sin\theta,\qquad
  q = \dot{\psi}\sin\phi\cos\theta,\qquad
  r = \dot{\psi}\cos\phi\cos\theta.
  \label{eq:turn_rates}
\end{equation}

Unlike straight flight, the turning trim condition involves a steady but \emph{non-zero} net force and non-zero angular rates.  The trim unknowns are $(\alpha,\,\delta_e,\,\delta_a,\,\delta_r)$, with the aileron deflection accommodating the lateral asymmetry of the turning flight.  Four residual equations are solved:
\begin{equation}
  \begin{aligned}
    C_Z + \frac{mg\cos\phi\cos\theta}{\bar{q}\,S} &= 0, \\
    C_Y + \frac{mg\cos\theta\sin\phi}{\bar{q}\,S} &= 0, \\
    C_m = 0, \quad C_l &= 0.
  \end{aligned}
  \label{eq:trim_turn}
\end{equation}

Using the same 9-DOF dynamics---with gravity split by the bank angle as in~\eqref{eq:trim_turn}, the steady turn rates of~\eqref{eq:turn_rates}, and the thrust moment---a grid of 12 dynamic pressures $\bar q\in[4000,\,15000]$~Pa and 6 turn radii $R\in\{60,80,100,120,160,200\}\times10^3$~m (72 candidate points) is evaluated. Of these, 58 converge to in-distribution trim solutions; the remainder (tightest radii at high $\bar q$) fail the distribution gate or the trim solve.

Jacobian analysis at the 58 converged points yields 33 stable, 13 neutral ($0<\max\mathrm{Re}(\lambda_i)<0.01$), and 12 unstable conditions. The strong instabilities are a divergent aperiodic \emph{Phugoid} at the tightest turns and lowest dynamic pressures ($\max\mathrm{Re}(\lambda)\approx+0.34$ to $+0.36$); the remaining unstable points are mild slow-mode (near-neutral) divergences. As in straight flight, the strongly unstable mode is the Phugoid.

\begin{figure}[h!]
  \centering
  \includegraphics[width=\textwidth]{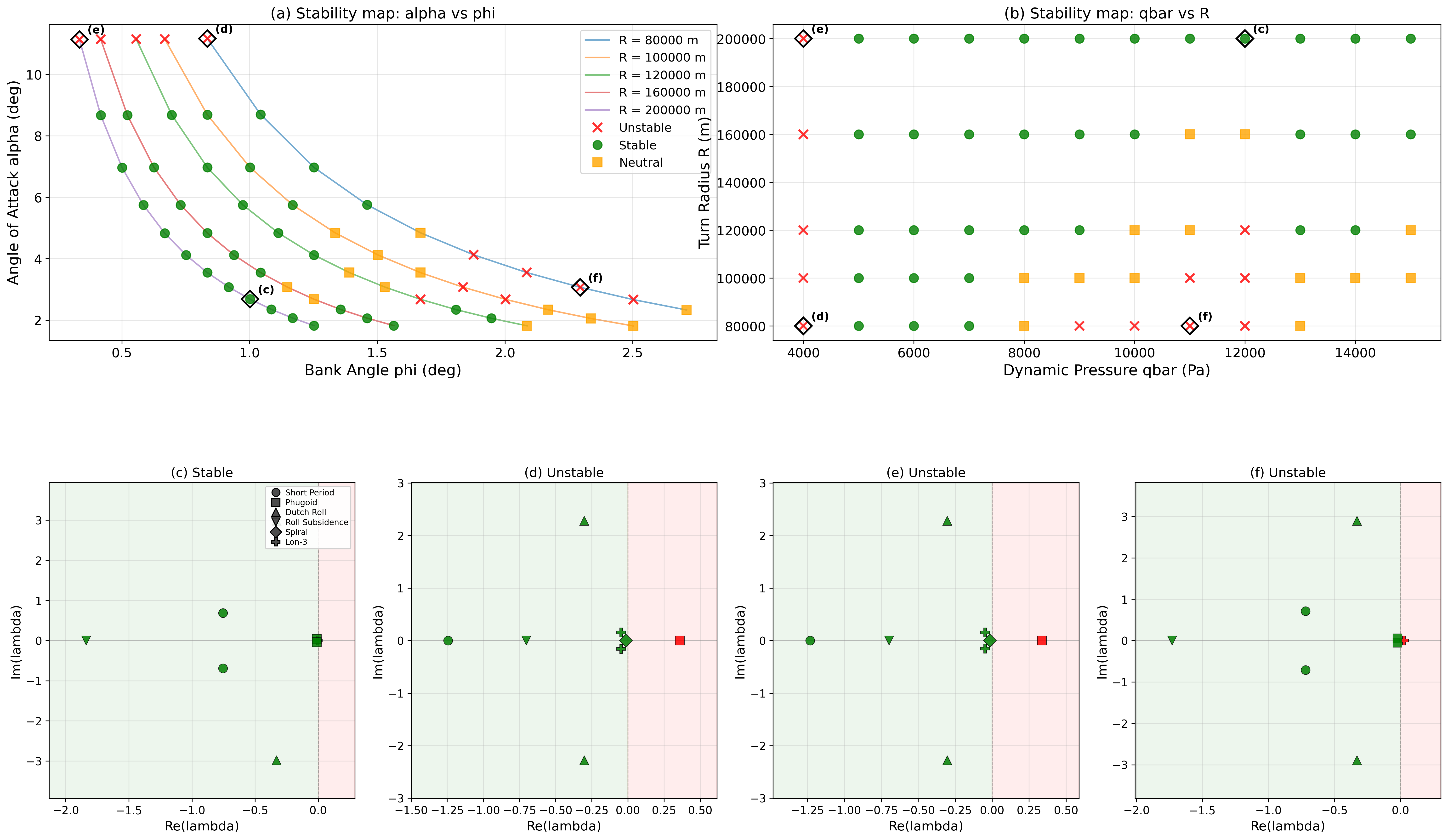}
  \caption{Coordinated-turn stability analysis from the 9-DOF (gravity-coupled, thrust-moment) model. \emph{Top:} stability maps of trim angle of attack versus bank angle at different turn radii, and in the $(\bar q,R)$ plane (green = stable, orange = neutral, red = unstable). \emph{Bottom:} representative Jacobian eigenvalue spectra. Strong instabilities (a divergent Phugoid) appear at the tightest radii and lowest dynamic pressures where $\alpha$ is elevated.}
  \label{fig:stability_turn}
\end{figure}

Figure~\ref{fig:stability_turn} presents the coordinated turn stability results.  The left panel shows the trim angle of attack versus bank (roll) angle for each turn radius, with stability markers overlaid.  The right panel displays the stability classification in the $(V,R)$ plane. 

\subsubsection{Summary of Stability Findings}
\label{sssec:stab_summary}

\begin{table}[h!]
  \centering
  \caption{Summary of stability analysis results.}
  \label{tab:stability_summary}
  \begin{tabular}{llcccc}
    \toprule
    Analysis & Condition & Points & Stable & Neutral & Unstable \\
    \midrule
    Straight flight &
      $\bar{q}\times\gamma$ trim grid &
      48 & 17 & 11 & 20 \\
    Coordinated turn &
      $\bar{q}\times R$ steady grid &
      58 & 33 & 13 & 12 \\
    \bottomrule
  \end{tabular}
\end{table}

Table~\ref{tab:stability_summary} consolidates the stability results across both analyses. Several consistent patterns emerge:
\begin{itemize}
  \item The \emph{Short Period} mode is robustly stable across all estimated trim conditions, with eigenvalue real parts in the range $\mathrm{Re}(\lambda) \approx -0.4$ to $-3.6$~rad/s.
  \item The \emph{Phugoid} mode is the most frequently unstable, particularly at low dynamic pressures.
  \item The \emph{Dutch Roll} mode is generally well-damped.
  \item The \emph{Roll Subsidence} mode is consistently stable. The \emph{Spiral} mode is stable in most trim conditions but becomes mildly unstable (a slow aperiodic bank divergence, $\mathrm{Re}(\lambda)\lesssim+0.02$) at higher climb angles once the roll-attitude state is retained in the 9-DOF linearization.
\end{itemize}

These results demonstrate that the differentiable ForceNet model enables efficient and physically interpretable stability analysis across a wide range of trim flight conditions, spanning straight-and-level flight and coordinated turns.

\subsection{Validation Against Nonlinear Free-Response Simulation}
\label{ssec:validation}

The trim and eigenvalue predictions above are produced by the ForceNet model; we now validate them against independent nonlinear simulation. We use \texttt{JSBSim} to fly 15 flight conditions (denoted C43--C57) as controls-frozen \emph{free responses}: each run is initialized slightly off the model's trim and integrated with the control surfaces held fixed, so the resulting transient is a superposition of the aircraft's natural modes, $\delta\mathbf{x}(t)=\sum_i c_i e^{\lambda_i t}$. These conditions lie at low dynamic pressure ($\bar q\approx 2.7$--$5$~kPa) and were \emph{not} part of the ForceNet training set, so the comparison is a genuine generalization test.

\subsubsection{Trim-Condition Validation}

\begin{figure}[h!]
  \centering
  \includegraphics[width=\textwidth]{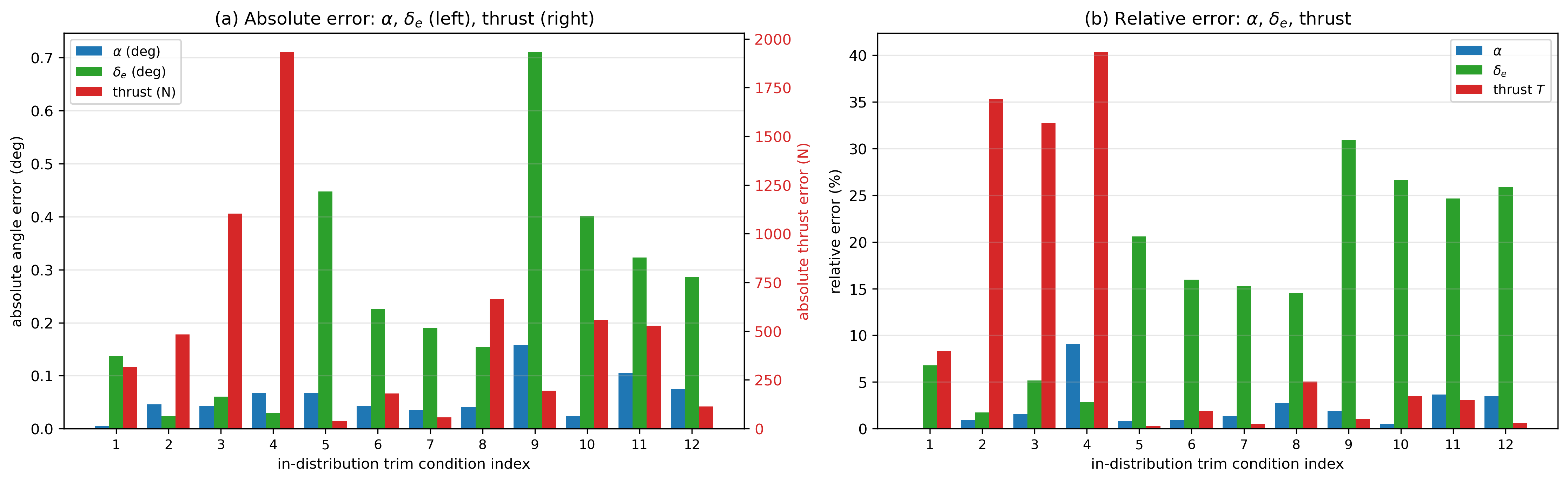}
  \caption{Trim-condition validation for the 12 in-distribution conditions (indexed 1--12; indices 1--4 are the $\gamma=-5^\circ$ descents). \emph{(a)} Absolute error, with the angles---angle of attack $\alpha$ and elevator $\delta_e$---on the left axis (degrees, both sub-degree) and the required thrust $T$ on the right axis (Newtons). \emph{(b)} Relative error in $\alpha$, $\delta_e$, and the required trim thrust $T$. The angle of attack---the aerodynamic flight condition---is reproduced to a median of $1.5\%$; the larger relative errors in $\delta_e$ and $T$ stem from their \emph{small trim magnitudes} at these conditions (elevator $\sim$1--2$^\circ$; thrust only $\sim$1--5~kN in the low-speed descents), so a sub-degree / few-hundred-Newton offset becomes a large fraction. For the climb and level conditions (indices 5--12), where the thrust is $9$--$19$~kN, it matches to within a few percent, confirming an accurate predicted drag. (Pitch attitude is omitted because $\theta=\alpha+\gamma$ at the imposed flight-path angle gives it the same error as $\alpha$.)}
  \label{fig:val_trim}
\end{figure}

For each condition we solve the model's straight-flight trim and compare it to the settled JSBSim trim (the tail-time average of the trajectory). The model converges for 14 of the 15 conditions, and two further conditions ($\max|z|>2$, the lowest-$\bar q$ Mach-0.275 cases) are excluded as out-of-distribution, leaving 12 in-distribution conditions (the non-convergent and out-of-distribution cases are treated in the limitations below). Across the in-distribution conditions the aerodynamic flight condition is reproduced accurately: the angle of attack---the primary trim state---matches the JSBSim trim to a median relative error of $1.5\%$ (mean absolute error $0.06^\circ$; Fig.~\ref{fig:val_trim}). Two secondary quantities carry larger \emph{relative} errors that stem from their small trim magnitudes rather than from model inaccuracy: the elevator ($\delta_e\sim$1--2$^\circ$; median $\sim$16\% relative but only $\sim$0.25$^\circ$ absolute, the pitch-moment setup floor discussed below), and the required thrust in the low-speed descents, where $T$ is only a few kN. For the climb and level conditions, where the thrust is $9$--$19$~kN, it matches to within a few percent---confirming that the predicted drag is accurate. (The pitch attitude is not shown: $\theta=\alpha+\gamma$ at the imposed flight-path angle gives it the same error as $\alpha$.) Thus the trim \emph{flight state} is accurate well within the training envelope.

\subsubsection{Eigenvalue and Mode Validation}

We next test whether the model's \emph{eigenvalues} match the modes actually present in the simulation. Linearizing the model at each run's steady operating point gives the predicted spectrum; from the same run we extract the dominant modal decay rate and frequency directly from the transient by fitting a damped sinusoid (a Laplace/pole-fit identification). Because these are symmetric longitudinal perturbations, only the longitudinal modes are excited, and the \emph{Phugoid} is the cleanly-excited mode.

\begin{figure}[h!]
  \centering
  \includegraphics[width=\textwidth]{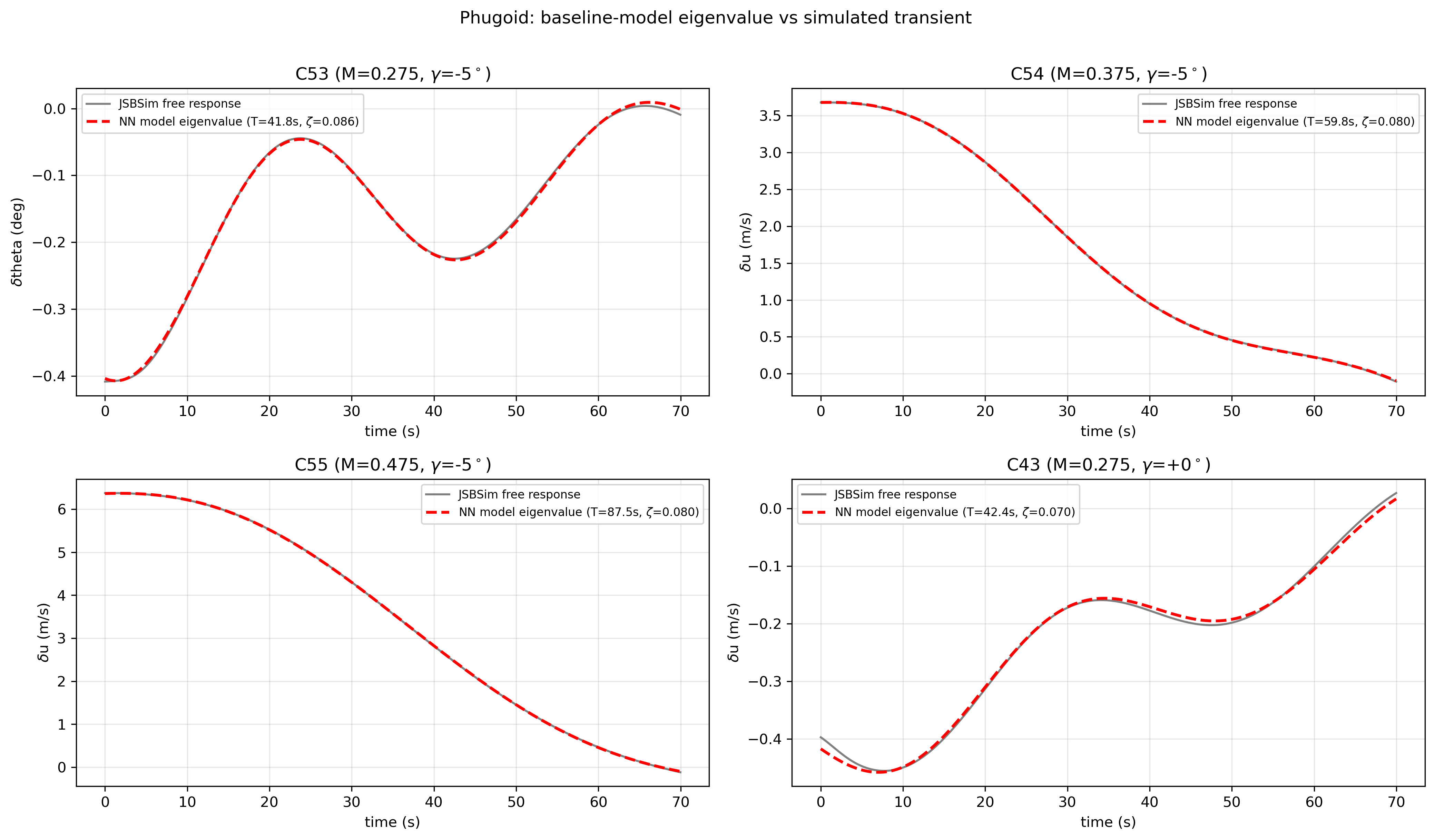}
  \caption{Phugoid validation: the JSBSim free-response transient (gray) overlaid with the reconstruction from the \emph{NN model} eigenvalue (red dashed), for four representative conditions. The linearization operating point is taken directly from the simulation data (the trajectory's steady state), so this comparison assesses only \emph{modal} accuracy (eigenvalue period and damping) and is independent of the model's trim-finding accuracy. In every case the red curve tracks the gray simulation, i.e.\ the model eigenvalue reproduces the simulated period and decay and the predicted Phugoid mode is correct.}
  \label{fig:val_overlay}
\end{figure}

\begin{figure}[h!]
  \centering
  \includegraphics[width=\textwidth]{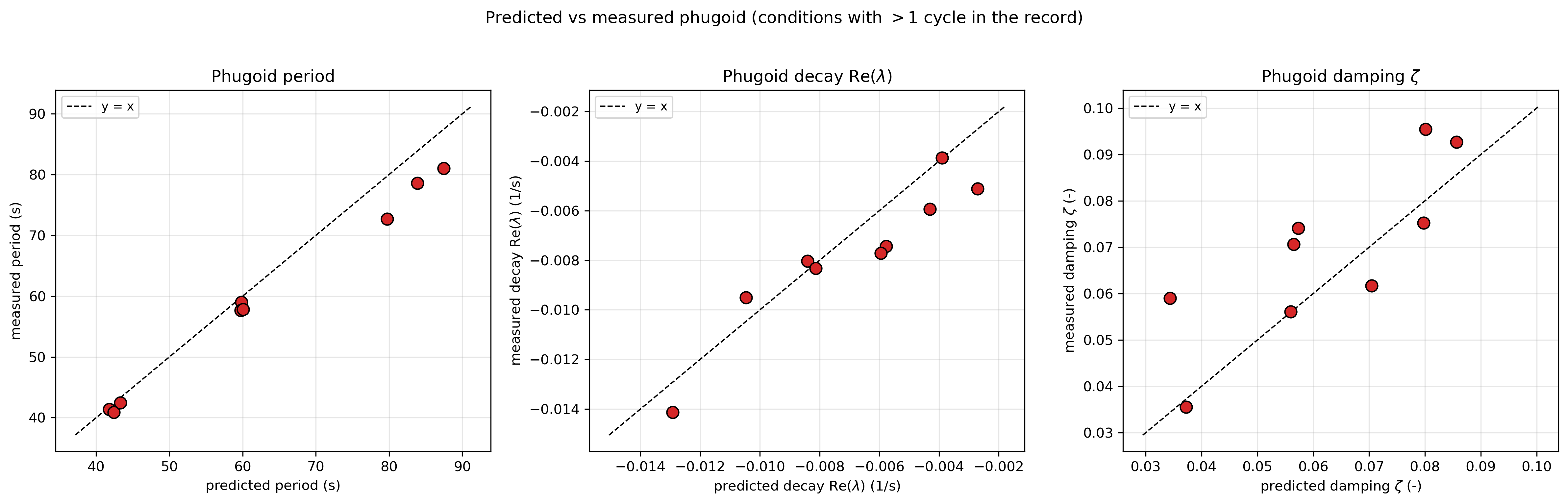}
  \caption{Predicted versus measured Phugoid period, decay rate $\mathrm{Re}(\lambda)$, and damping ratio $\zeta$, restricted to the conditions whose Phugoid completes more than one cycle within the record. The points fall on the $y=x$ line: when the simulated record is long enough to resolve the mode, the model predicts the correct Phugoid frequency, decay, and damping.}
  \label{fig:val_scatter}
\end{figure}

For the 9 conditions whose Phugoid completes more than one cycle within the $\sim$70~s record, the agreement is quantitative: the period matches to a median of 3.6\%, the damping ratio is $\zeta\approx0.06$ (model) versus $0.07$ (simulation), and the decay rate $\mathrm{Re}(\lambda)$ lies in $[-0.014,-0.003]$~s$^{-1}$ for both---all negative, i.e.\ a lightly damped, stable Phugoid (Figs.~\ref{fig:val_overlay} and \ref{fig:val_scatter}). The stable/neutral/unstable verdict agrees for 8 of these 9 conditions; the lone exception is a borderline stable/neutral split at the $\pm0.01$~s$^{-1}$ threshold.

\paragraph{Scope and limitations.}

Within the scope of the available data---in-distribution flight conditions with a sufficiently excited, sufficiently long free response---the model reproduces both the trim flight condition and the Phugoid mode. Four limitations bound this scope. (i) One condition (C48) fails to trim and two more are out-of-distribution ($\max|z|>2$) at the lowest dynamic pressures, at the edge of the maneuver training envelope; these are excluded from the trim comparison. (ii) The elevator trim carries a $\sim$16\% relative offset---a pitch-moment / CG-reference setup inconsistency rather than a coefficient-fit error, so it persists even where the aerodynamic coefficients are accurate; the required thrust likewise shows large relative errors in the low-speed descents, but only because the thrust there is small (a few kN), while the drag is matched to a few percent wherever the thrust is substantial. Both are small-denominator effects, not flight-state inaccuracies. (iii) The \emph{Short Period} decays within $\sim$5~s ($t_{1/2}\approx1.7$~s) and is too weakly excited to be recovered from a controls-frozen record, and the \emph{lateral-directional} modes (Dutch Roll, Roll Subsidence, Spiral) are not excited by these symmetric perturbations (the lateral states remain at the $10^{-5}$ noise level), so both are untested here. (iv) At the highest Mach numbers the Phugoid period exceeds the $\sim$70~s record ($<$1 cycle), so its decay and frequency are poorly separated; these cases are excluded from Fig.~\ref{fig:val_scatter}, and in a few of them the model predicts an over-damped (real) Phugoid split while the simulation still shows a slow oscillation. Validating the short-period and lateral modes, and the high-Mach Phugoid, would require longer records and asymmetric or control-doublet excitation.

\section{Limitations and next steps}
\label{sec:limitations}
Several extensions of the present framework remain. The global surrogate could be updated online through continual learning as new flight data become available, and generalized from a fixed state-to-load map toward an operator-learning formulation that captures a broader family of configurations. Coupling the differentiable surrogate directly with control-surface inputs would enable control-oriented and closed-loop stability studies. Higher-fidelity aerodynamic closure---for example, through CFD or Navier--Stokes-based corrections---could improve accuracy in regimes underrepresented in the training data. Extending the analysis beyond steady trim conditions to full time-varying trajectories, and validating the short-period and lateral-directional modes through dedicated excitation, are natural next steps. Finally, the reconstruction framework should be tested under realistic measurement conditions---sensor noise, irregular or sparse sampling, and partially missing state channels, which are the key challenges for direct force recovery from flight data---and uncertainty quantification at both stages would allow confidence bounds to be propagated into the trim and stability predictions.

\section{Summary and Conclusion}
In summary, the present work develops a two-stage trajectory-based framework for aerodynamic modeling and stability analysis. A PINN-based inverse formulation is first used to reconstruct maneuver-wise aerodynamic force and moment histories from observed aircraft trajectories under six-degree-of-freedom flight-dynamics constraints. These reconstructed loads are then used to train a global neural-network surrogate that maps flight states, controls, and environmental quantities to aerodynamic forces and moments. Owing to the differentiability of the learned model, local Jacobians can be evaluated efficiently and reused for trim computation and stability analysis over a wide range of steady operating conditions, including straight-and-level flight and coordinated turns. Numerical results on the F-16 demonstrate that this approach provides a unified route from trajectory data to aerodynamic-load modeling and downstream modal analysis, thereby offering a scalable alternative, or complement, to traditional point-by-point flight-test methodologies. The main directions for future work---extending the framework to realistic measurement conditions and incorporating uncertainty quantification at both stages---are discussed in Section~\ref{sec:limitations}.

\section*{Funding Sources}
This work was funded through GE Aerospace internal research and development.

\section*{Acknowledgments}
The authors thank their colleagues at GE Aerospace and the Brown University Division of Applied Mathematics for helpful discussions.

\bibliography{ref}

\appendix
\section{Coordinate Frames and Transformations}
\label{app:frames}
The governing equations~\eqref{eq:gov} are expressed across four right-handed frames, defined here together with the chain of transformations that relates them and underlies the kinematics and dynamics of Section~\ref{sec:model}.

\paragraph{Frames.}
\begin{itemize}
  \item \emph{Inertial} $\F_i$: an Earth-centered, non-rotating reference frame.
  \item \emph{Earth-fixed (ECEF)} $\F_e$: Earth-centered, rotating with the Earth at the rate $\Omega_e = 7.292115\times10^{-5}$~rad/s.
  \item \emph{Navigation (NED)} $\F_n$: a local north-east-down frame at the aircraft's latitude $\lambda$ and longitude $\Lambda$.
  \item \emph{Body (FRD)} $\F_b$: fixed to the airframe, with axes pointing forward, right, and down.
\end{itemize}

\paragraph{Elementary rotations.} With $c(\cdot)=\cos(\cdot)$ and $s(\cdot)=\sin(\cdot)$,
\begin{equation}
R_1(\phi)=\begin{bmatrix}1&0&0\\0&c\phi&s\phi\\0&-s\phi&c\phi\end{bmatrix},\quad
R_2(\theta)=\begin{bmatrix}c\theta&0&-s\theta\\0&1&0\\s\theta&0&c\theta\end{bmatrix},\quad
R_3(\psi)=\begin{bmatrix}c\psi&s\psi&0\\-s\psi&c\psi&0\\0&0&1\end{bmatrix}.
\end{equation}

\paragraph{Transformation chain $\F_i \to \F_e \to \F_n \to \F_b$.} The successive direction-cosine matrices are
\begin{align}
C_{e\leftarrow i}(t) &= R_3(\Omega_e t), \\
C_{n\leftarrow e}(\lambda,\Lambda) &=
\begin{bmatrix}
-s\lambda\,c\Lambda & -s\lambda\,s\Lambda & c\lambda\\
-s\Lambda & c\Lambda & 0\\
-c\lambda\,c\Lambda & -c\lambda\,s\Lambda & -s\lambda
\end{bmatrix}, \\
C_{b\leftarrow n}(\Phi) &= R_1(\phi)\,R_2(\theta)\,R_3(\psi),
\end{align}
so that a vector is carried from the inertial to the body frame by $C_{b\leftarrow i} = C_{b\leftarrow n}\,C_{n\leftarrow e}\,C_{e\leftarrow i}$. The body-to-NED matrix appearing in the translational kinematics~\eqref{eq:transkin} is the transpose $C_{n\leftarrow b}=C_{b\leftarrow n}^\top$.

\paragraph{Euler kinematics.} The attitude kinematics~\eqref{eq:rotkin} use
\begin{equation}
H(\Phi)=
\begin{bmatrix}
1 & s\phi\tan\theta & c\phi\tan\theta\\
0 & c\phi & -s\phi\\
0 & s\phi/c\theta & c\phi/c\theta
\end{bmatrix},
\end{equation}
which maps the body angular rates $\bom=(p,q,r)^\top$ to the Euler-angle rates $\dot{\bphi}$ and is singular at $\theta=\pm\pi/2$.

\paragraph{Flat-Earth approximation.} The governing equations~\eqref{eq:gov} retain the Earth-rotation terms through $\bm{\omega}_e^{b}$ and $\bm{a}_{\mathrm{cf}}^{b}$. These are small: the Earth rate $\Omega_e\approx7.3\times10^{-5}$~rad/s yields Coriolis and centrifugal accelerations below $0.05$~m/s$^2$, three orders of magnitude smaller than gravity. Accordingly, the trajectory-wise reconstruction (Section~\ref{ssec:PINN}) and the trim and linear-stability analysis (Section~\ref{ssec:stability}) adopt the flat-Earth approximation, identifying $\F_i$ with $\F_e$ and setting $\bm{\omega}_e^{b}=\bm{a}_{\mathrm{cf}}^{b}=\bm 0$.

\end{document}